\documentclass{aastex701}

\usepackage{natbib} 
\usepackage{tabu}
\usepackage{amsmath}
\usepackage{todonotes}
\usepackage{multirow}
\usepackage{booktabs}

\usepackage{graphicx} 
\usepackage{subfig}

\begin{document}

\title{Searches for Neutrino Emission from Galactic X-Ray Binaries with Twelve Years of IceCube Track and Cascade Data}

\affiliation{III. Physikalisches Institut, RWTH Aachen University, D-52056 Aachen, Germany}
\affiliation{Department of Physics, University of Adelaide, Adelaide, 5005, Australia}
\affiliation{Dept. of Physics and Astronomy, University of Alaska Anchorage, 3211 Providence Dr., Anchorage, AK 99508, USA}
\affiliation{School of Physics and Center for Relativistic Astrophysics, Georgia Institute of Technology, Atlanta, GA 30332, USA}
\affiliation{Dept. of Physics, Southern University, Baton Rouge, LA 70813, USA}
\affiliation{Dept. of Physics, University of California, Berkeley, CA 94720, USA}
\affiliation{Lawrence Berkeley National Laboratory, Berkeley, CA 94720, USA}
\affiliation{Institut f{\"u}r Physik, Humboldt-Universit{\"a}t zu Berlin, D-12489 Berlin, Germany}
\affiliation{Fakult{\"a}t f{\"u}r Physik {\&} Astronomie, Ruhr-Universit{\"a}t Bochum, D-44780 Bochum, Germany}
\affiliation{Universit{\'e} Libre de Bruxelles, Science Faculty CP230, B-1050 Brussels, Belgium}
\affiliation{Vrije Universiteit Brussel (VUB), Dienst ELEM, B-1050 Brussels, Belgium}
\affiliation{Dept. of Physics, Simon Fraser University, Burnaby, BC V5A 1S6, Canada}
\affiliation{Department of Physics and Laboratory for Particle Physics and Cosmology, Harvard University, Cambridge, MA 02138, USA}
\affiliation{Dept. of Physics, Massachusetts Institute of Technology, Cambridge, MA 02139, USA}
\affiliation{Dept. of Physics and The International Center for Hadron Astrophysics, Chiba University, Chiba 263-8522, Japan}
\affiliation{Department of Physics, Loyola University Chicago, Chicago, IL 60660, USA}
\affiliation{Dept. of Physics and Astronomy, University of Canterbury, Private Bag 4800, Christchurch, New Zealand}
\affiliation{Dept. of Physics, University of Maryland, College Park, MD 20742, USA}
\affiliation{Dept. of Astronomy, Ohio State University, Columbus, OH 43210, USA}
\affiliation{Dept. of Physics and Center for Cosmology and Astro-Particle Physics, Ohio State University, Columbus, OH 43210, USA}
\affiliation{Niels Bohr Institute, University of Copenhagen, DK-2100 Copenhagen, Denmark}
\affiliation{Dept. of Physics, TU Dortmund University, D-44221 Dortmund, Germany}
\affiliation{Dept. of Physics and Astronomy, Michigan State University, East Lansing, MI 48824, USA}
\affiliation{Dept. of Physics, University of Alberta, Edmonton, Alberta, T6G 2E1, Canada}
\affiliation{Erlangen Centre for Astroparticle Physics, Friedrich-Alexander-Universit{\"a}t Erlangen-N{\"u}rnberg, D-91058 Erlangen, Germany}
\affiliation{Physik-department, Technische Universit{\"a}t M{\"u}nchen, D-85748 Garching, Germany}
\affiliation{D{\'e}partement de physique nucl{\'e}aire et corpusculaire, Universit{\'e} de Gen{\`e}ve, CH-1211 Gen{\`e}ve, Switzerland}
\affiliation{Dept. of Physics and Astronomy, University of Gent, B-9000 Gent, Belgium}
\affiliation{Dept. of Physics and Astronomy, University of California, Irvine, CA 92697, USA}
\affiliation{Karlsruhe Institute of Technology, Institute for Astroparticle Physics, D-76021 Karlsruhe, Germany}
\affiliation{Karlsruhe Institute of Technology, Institute of Experimental Particle Physics, D-76021 Karlsruhe, Germany}
\affiliation{Dept. of Physics, Engineering Physics, and Astronomy, Queen's University, Kingston, ON K7L 3N6, Canada}
\affiliation{Department of Physics {\&} Astronomy, University of Nevada, Las Vegas, NV 89154, USA}
\affiliation{Nevada Center for Astrophysics, University of Nevada, Las Vegas, NV 89154, USA}
\affiliation{Dept. of Physics and Astronomy, University of Kansas, Lawrence, KS 66045, USA}
\affiliation{UCLouvain, Centre for Cosmology, Particle Physics and Phenomenology, CP3, Chemin du Cyclotron 2, 1348 Louvain-la-Neuve, Belgium}
\affiliation{Department of Physics, Mercer University, Macon, GA 31207-0001, USA}
\affiliation{Dept. of Astronomy, University of Wisconsin{\textemdash}Madison, Madison, WI 53706, USA}
\affiliation{Dept. of Physics and Wisconsin IceCube Particle Astrophysics Center, University of Wisconsin{\textemdash}Madison, Madison, WI 53706, USA}
\affiliation{Institute of Physics, University of Mainz, Staudinger Weg 7, D-55099 Mainz, Germany}
\affiliation{Department of Physics, Marquette University, Milwaukee, WI 53201, USA}
\affiliation{Institut f{\"u}r Kernphysik, Universit{\"a}t M{\"u}nster, D-48149 M{\"u}nster, Germany}
\affiliation{Bartol Research Institute and Dept. of Physics and Astronomy, University of Delaware, Newark, DE 19716, USA}
\affiliation{Dept. of Physics, Yale University, New Haven, CT 06520, USA}
\affiliation{Columbia Astrophysics and Nevis Laboratories, Columbia University, New York, NY 10027, USA}
\affiliation{Dept. of Physics, University of Oxford, Parks Road, Oxford OX1 3PU, United Kingdom}
\affiliation{Dipartimento di Fisica e Astronomia Galileo Galilei, Universit{\`a} Degli Studi di Padova, I-35122 Padova PD, Italy}
\affiliation{Dept. of Physics, Drexel University, 3141 Chestnut Street, Philadelphia, PA 19104, USA}
\affiliation{Physics Department, South Dakota School of Mines and Technology, Rapid City, SD 57701, USA}
\affiliation{Dept. of Physics, University of Wisconsin, River Falls, WI 54022, USA}
\affiliation{Dept. of Physics and Astronomy, University of Rochester, Rochester, NY 14627, USA}
\affiliation{Department of Physics and Astronomy, University of Utah, Salt Lake City, UT 84112, USA}
\affiliation{Dept. of Physics, Chung-Ang University, Seoul 06974, Republic of Korea}
\affiliation{Oskar Klein Centre and Dept. of Physics, Stockholm University, SE-10691 Stockholm, Sweden}
\affiliation{Dept. of Physics and Astronomy, Stony Brook University, Stony Brook, NY 11794-3800, USA}
\affiliation{Dept. of Physics, Sungkyunkwan University, Suwon 16419, Republic of Korea}
\affiliation{Institute of Physics, Academia Sinica, Taipei, 11529, Taiwan}
\affiliation{Dept. of Physics and Astronomy, University of Alabama, Tuscaloosa, AL 35487, USA}
\affiliation{Dept. of Astronomy and Astrophysics, Pennsylvania State University, University Park, PA 16802, USA}
\affiliation{Dept. of Physics, Pennsylvania State University, University Park, PA 16802, USA}
\affiliation{Dept. of Physics and Astronomy, Uppsala University, Box 516, SE-75120 Uppsala, Sweden}
\affiliation{Dept. of Physics, University of Wuppertal, D-42119 Wuppertal, Germany}
\affiliation{Deutsches Elektronen-Synchrotron DESY, Platanenallee 6, D-15738 Zeuthen, Germany}

\author[0000-0001-6141-4205]{R. Abbasi}
\affiliation{Department of Physics, Loyola University Chicago, Chicago, IL 60660, USA}
\email{rabbasi@luc.edu}

\author[0000-0001-8952-588X]{M. Ackermann}
\affiliation{Deutsches Elektronen-Synchrotron DESY, Platanenallee 6, D-15738 Zeuthen, Germany}
\email{markus.ackermann@desy.de}

\author{J. Adams}
\affiliation{Dept. of Physics and Astronomy, University of Canterbury, Private Bag 4800, Christchurch, New Zealand}
\email{jenni.adams@canterbury.ac.nz}

\author[0000-0003-2252-9514]{J. A. Aguilar}
\affiliation{Universit{\'e} Libre de Bruxelles, Science Faculty CP230, B-1050 Brussels, Belgium}
\email{juanan.aguilar@icecube.wisc.edu}

\author[0000-0003-0709-5631]{M. Ahlers}
\affiliation{Niels Bohr Institute, University of Copenhagen, DK-2100 Copenhagen, Denmark}
\email{mahlers@icecube.wisc.edu}

\author[0009-0001-2444-4162]{S. Ali}
\affiliation{Dept. of Physics and Astronomy, University of Kansas, Lawrence, KS 66045, USA}
\email{shoukat@ku.edu}

\author{O. Altug}
\affiliation{III. Physikalisches Institut, RWTH Aachen University, D-52056 Aachen, Germany}
\email{oemer.altug@rwth-aachen.de}

\author{N. M. Amin}
\affiliation{Bartol Research Institute and Dept. of Physics and Astronomy, University of Delaware, Newark, DE 19716, USA}
\email{moureen@udel.edu}

\author[0000-0001-9394-0007]{K. Andeen}
\affiliation{Department of Physics, Marquette University, Milwaukee, WI 53201, USA}
\email{karen.andeen@icecube.wisc.edu}

\author[0000-0003-4186-4182]{C. Arg{\"u}elles}
\affiliation{Department of Physics and Laboratory for Particle Physics and Cosmology, Harvard University, Cambridge, MA 02138, USA}
\email{carlos.arguelles@icecube.wisc.edu}

% ...

\collaboration{419}{IceCube Collaboration}

\begin{abstract}
    Recently, the IceCube Neutrino Observatory has observed an excess of astrophysical neutrino emission from the Galactic plane. This signal indicates the presence of hadronic cosmic-ray accelerators in the Milky Way. X-ray binaries consist of stellar-mass black holes or neutron stars in orbit with a companion star. These highly-variable, jetted, Galactic sources are favorable sites of high-energy particle acceleration and neutrino production. We perform multiple searches for Galactic neutrino emission associated with such objects utilizing twelve years of combined track and cascade data from IceCube. In the first search, existing leptohadronic modeling motivates individual, multiwavelength correlation analyses of a small selection of 5 target-of-opportunity sources. The most significant excess of this search is found from MAXI J1836-194, with a global $p$-value of 0.63. In the second search, a broader set of 75 sources is selected from a catalog of known X-ray binaries observed with the Swift Observatory, based on the variability and excess variance of their light curves. A time-dependent correlation analysis between this hard X-ray data and neutrino data is performed for each source. The most significant source is IGR J19140+0951 with a global $p$-value of 0.503. Last, two analyses testing emission from the entire source selection are performed. The most significant of these analyses assumed equal weighting for all sources, with a global $p$-value of 0.438. It appears unlikely that transient emission from X-ray binaries contributes a substantial amount to the observed Galactic neutrino flux under common models of jet formation and high-energy particle acceleration.
\end{abstract}

\keywords{\uat{X-ray binary stars}{1811} --- \uat{Neutrino astronomy}{1100} --- \uat{High energy astrophysics}{739} --- \uat{Time domain astronomy}{2109} --- \uat{Relativistic jets}{1390} --- \uat{Stellar accretion disks}{1579}}

\section{Introduction}
\label{Sec1}

The IceCube Neutrino Observatory first established a near-isotropic flux of high-energy astrophysical neutrinos over a decade ago \citep{Aartsen_2013a}. In recent years, a fraction of this flux has been attributed to the extended Galactic plane with increasing significance \citep{gp_2023,Abbasi2026GalacticPlane}. However, it remains unclear what amount of this Galactic flux is associated with hadronic interactions and neutrino production at the sites of individual sources, and what fraction is produced from diffuse cosmic-ray interactions with the interstellar medium. While previous publications have attempted to identify individual neutrino sources within the Galactic plane, these searches have so far not included any modeling of the diffuse Galactic plane neutrino emission \citep{galactic_plane,gp_sources_ESTES}. This work presents the first search for Galactic time-variable neutrino sources that employs new techniques to account for a potential steady, diffuse Galactic emission.

X-ray binaries (XRBs) consist of a stellar mass compact object in orbit with a stellar companion \citep{Remillard_2006}. The orbital distance is close enough to allow for accretion of material and gas from the companion star and the formation of an accretion disk. Commonly, the companion is an evolved late-stage star with an extended atmosphere, providing a larger reservoir of loosely bound gas at larger radii that can be readily accreted by the compact object. The formation of a jet from turbulence within the disk follows, relativistically beaming populations of accelerated leptonic and hadronic cosmic rays. Strongly jetted sources are commonly described as microquasars, in analogy to quasar active galactic nuclei. These objects show substantial multiwavelength variability across few-month or few-year timescales. These Galactic sources are favorable candidate sites for high-energy particle acceleration as well as laboratories for the formation of disk-jet systems \citep{1985PhRvL..54.2265G, 1985NCimC...8..185B,  Fang_2024, xrbs_2025,xrbs_2026,pevatron_2026}. 

Previous studies have attempted to identify neutrino emission from XRBs \citep{Abbasi_2022_xrbs}, including searching for periodic and flaring emission. Compared to previous results, the searches conducted here utilize additional years of IceCube neutrino data, more detailed modeling of neutrino emission from XRBs, methods to identify potential neutrino emission from the entire catalog population in addition to individual sources, and methods to distinguish individual XRB emission from the diffuse Galactic plane neutrino emission.

While studied extensively at radio and X-ray wavelengths over the past several decades, gamma-ray observations with sufficient sensitivity at energies in excess of tens of TeV have only recently become available. High-energy gamma-ray emission may act as an indicator of hadronic particle populations, but forward modeling of the expected radiative spectra is likely not yet sufficiently understood to provide definitive statements on these underlying particle spectra \citep{PhysRev.137.B1306}. Still, we note several promising recent observations from HAWC and LHAASO indicate gamma-ray emission in excess of ten TeV from selected XRBs \citep{Cao_2025, Albert:2023fp}. Some sources, such as Cygnus X-3, are known to be time-variable, while many others are observed as steady emitters.

Section \ref{Sec2} presents a theoretical description of neutrino emission from XRBs. Section \ref{Sec3} describes the IceCube detector and neutrino data selection. Section \ref{Sec4} describes the analysis methods used to identify evidence of neutrino emission. Sections \ref{Sec5} and \ref{Sec6} describe the results for the different searches we performed, and Section \ref{Sec7} presents our conclusions.

In this work, we perform two motivated searches for neutrino emission from X-ray binaries drawing on theoretical predictions. In the first, here called the model-motivated search as presented in Section \ref{Sec5}, we consider the five black hole X-ray binaries with neutrino fluxes predicted from leptohadronic modeling within several orders of magnitude of IceCube's sensitivity. We perform a number of time-dependent analyses for each source correlating IceCube neutrino data with X-ray data from the Monitor of All-Sky X-ray Image (MAXI) \citep{Mihara_2022} and Swift/Burst Alert Telescope (Swift/BAT) \citep{Krimm_2013} as well as gamma-ray data from the Fermi Large Area Telescope (Fermi-LAT) \citep{Abdollahi_2023}. Additionally, we perform a separate analysis for each source correlating neutrino data with the binary period of each system.

In the second search, here called the variability-selected search as presented in Section \ref{Sec6}, we consider the Swift catalog of X-ray binary light curves \citep{Krimm_2013}, selecting 75 sources based on the excess variance of each light curve. For each source, we perform a time-dependent analysis between hard X-ray and neutrino data. This assumption represents a common prediction of many models of disk-jet systems, that non-thermal particle acceleration associated with a harder energy spectrum from the disk traces jet formation. We also perform two analyses on the population as a whole, testing both an assumption of equal neutrino intensity from all sources and a neutrino intensity weighted by the time-averaged Swift X-ray flux. 

While our first search provides a more exhaustive study of several well-known and promising sources, our second search provides a broader study following more canonical expectations for X-ray binaries. The relative completeness of this second search also allows for an estimation of the total population flux. 

\section{Particle Acceleration in X-ray Binaries}
\label{Sec2}

\subsection{The X-ray Binary Disk-Jet System }
\label{Sec2.1}
The cyclic nature or hysteresis of radiative emission from XRBs is a well-established characteristic of such systems \citep{Remillard_2006}. This multiwavelength behavior was initially recognized in X-rays, allowing early studies of their time-varying X-ray energy spectra. Today, the variable emission of such sources is generally linked to two spatial regions – the accretion disk exhibiting both thermal and non-thermal radiation at X-ray wavelengths, and the transient jet associated with both radio-gamma-ray emission from non-thermal processes. The exact spatial origin of the observed, non-thermal X-ray emission is not entirely understood, and may relate to scattered photons within a hot corona around the disk, a forming jet base, or a transitionary feeding region between the disk and jet.

XRBs present distinct spectral states. While there are some exceptions, the following signatures are commonly observed:
\begin{itemize}
    \item \textbf{A Luminous, Thermal Spectrum.} In this state, thermal emission from frictive forces between relatively organized gaseous flows in the disk dominates. Softer, lower-energy X-ray emission exceeds harder, higher-energy X-rays in intensity. This may correspond to a relatively thin disk.
    \item \textbf{A Dim, Soft Power Law Spectrum.} The thermal component has dimmed and begins to become sub-dominant to a growing non-thermal component from the accretion disk. This may present a softer power law index ($\sim$2.5).
    \item \textbf{A Hard Power Law Spectrum.} A hard power-law is observed. High-energy X-rays are likely increased in intensity relative to the thermal state, and softer energies may decrease. Jets are often observed during this phase.
    \item \textbf{A Bright, Soft Power Law Spectrum.} A soft power-law is again observed, now at higher intensities. Sporadic jets may be observed during this state. The system would then return to a state of thermal emission.
\end{itemize}
These states trace a single cycle of accretion and jet production \citep{Remillard_2006}. This hysteresis cycle has been established for a number of XRBs, though small phenomenological variations are regularly observed, especially related to the relative intensities between wavelengths \citep{Bright_2025, Dunn_2010}. Recent work focuses on the physical mechanisms driving these spectral signatures and transitions \citep{Scepi_2024, huang2025magneticaccretionflowexplains, Raha_2026}. 

A physical interpretation of these X-ray observations and the linkage to jet formation has also been of interest over the last twenty years. Thermal disks are likely low-accretion periods. Turbulence in the disk begins to develop and a soft non-thermal spectrum is observed. The hard power-law spectrum corresponds to a thick accretion flow, where both magnetic flux and matter are accreted onto the black hole. As magnetic pressure builds around the inner accretion region and balances gravitational forces, a `magnetically arrested disk' (MAD) could be formed, leading to episodic jet formation \citep{Narayan_2003}. As the inner material is released, the disk relaxes back to a thin, thermal flow. This is one of multiple proposed interpretations. While the nature of the thermal, thin disk is widely accepted, different models cite a variety of reasons for the development of a non-thermal component and eventual, episodic jet production \citep{Begelman:2014mfa, Petrucci_2008, RevModPhys.70.1, Nixon:2013bea}. In all cases, we expect particle acceleration to be modulated on the scale of this hysteresis cycle. 

\subsection{Routes to Neutrino Production}
\label{Sec2.2}

In general, both leptonic and hadronic particle populations are expected within the disk and hot, ionized corona. Under a standard neutrino production model, hadrons entrained within the jet can be accelerated to high energies, and interactions between these hadrons and other gaseous populations within or around the jet may lead to pion production,
\begin{equation}
    p + p \rightarrow 
    \begin{cases}
      \pi^{0} + X & \text{1/3 of time},\\
      \pi^{+} + X & \text{1/3 of time},\\
      \pi^{-} + X & \text{1/3 of time}.\\
    \end{cases}       
\end{equation}
Here, $X$ are additional collision products. These ratios vary as a function of energy, but are a sufficient approximation for our relevant energy ranges. These charged pions then decay to neutrinos, 
\begin{align}
    \pi^{+} &\rightarrow \mu^{+} + \nu_{\mu} \rightarrow \bar{\nu}_{\mu} + e^{+} + \nu_{e} + \nu_{\mu},   \\ 
    \pi^{-} &\rightarrow \mu^{-} + \bar{\nu}_{\mu} \rightarrow \nu_{\mu} + e^{-} + \bar{\nu}_{e} + \bar{\nu}_{\mu}  .
\end{align}
While this production channel is feasible at any energy, it requires a high proton density for efficient production. The ratio of neutrino flavors produced at the source is $(\bar{\nu}_{e}, \bar{\nu}_{\mu}, \bar{\nu}_{\tau}) = (\nu_{e}, \nu_{\mu}, \nu_{\tau}) = (1:2:0)$ \citep{winter_2010}. Previous works have explored potential $pp$ interaction scenarios from the perspective of jet interactions with both ejected winds and stellar material \citep{1991ApJ...381..220A, Romero_2003, Bednarek_2005}.

At higher center-of-mass energies, an additional channel for neutrino production between photons and hadrons becomes available, 
\begin{equation}
    p + \gamma \rightarrow \Delta^{+} \rightarrow 
    \begin{cases}
      \pi^{+} + n & \text{1/3 \textrm{time}},\\
      \pi^{0} + p & \text{2/3 \textrm{time}}.\\
    \end{cases}       
\end{equation}
Here, the intermediate production of a $\Delta(1232)$ or heavier resonance enables neutrino production at the highest energies. Depending on the hadronic cosmic-ray energy spectrum, and energies of photons within and round the jet, this channel may provide a more efficient route to high-energy neutrino production in jetted sources. As positively charged pions are largely produced, the resulting flavor ratio at the source is, $(\bar{\nu}_{e}, \bar{\nu}_{\mu}, \bar{\nu}_{\tau}) = (0:1:0), (\nu_{e}, \nu_{\mu}, \nu_{\tau}) = (1:1:0)$ \citep{winter_2010}. A number of earlier works have characterized hadronic interactions with potential radiative fields associated with the jet, disk environment, and stellar companion \citep{Levinson_2001,Distefano_2002, refId0}. 

While the bright, beamed jets of XRBs are commonly expected as sites of particle collisions, it is also worth considering the potential for neutrino production associated more closely with the accretion disk or stellar winds. Past works have explored cosmic-ray acceleration driven by the magnetosphere of the compact object and interaction with local gaseous regions \citep{1985PhRvL..54.2265G, 1985PhRvD..32.1145K, 1985NCimC...8..185B, Anchordoqui_2003}.

Recent IceCube analyses have revealed an excess of astrophysical neutrino emission from X-ray bright Seyfert galaxies, most likely related to accelerated particles in the disk or corona \citep{ngc_1068, x_ray_bright_seyferts, Kheirandish_2021, Abbasi_2026}. As different neutrino energy spectra would be expected from disk-related production and jet production, Galactic XRBs provide an additional window to potentially understand the energy budgets and environments of either region \citep{Fang_2024}. 

\section{IceCube Track and Cascade Data Selections}
\label{Sec3}

IceCube is a neutrino obervatory consisting of approximatly one cubic-kilometer of instrumented glacial ice at the geographic South Pole. In 2026, the IceCube Upgrade deployed additional instrumentation. However, we only use data collected prior to the deployment of the Upgrade. In the pre-Upgrade configuration, 5,160 photosensors are placed in a lattice with $\sim17$ meter vertical spacing. 60 sensors are distributed across each of 86 vertically deployed cables between 1.5 and 2.5 kilometers in depth. Each cable provides power and communications from a data collection house above the ice. Each sensor contains a hemispherical, downward-facing 10-inch diameter photomultiplier tube which detects the photons emitted by charged particles traveling through the ice \citep{icecube_technical}. 

Within IceCube's sensitive energy range ($\sim100\,\mathrm{GeV}-\sim10\,\mathrm{PeV}$), neutrinos primarily interact with nuclei of the surrounding rock and ice through neutral-current and charged-current channels. In a neutral-current interaction, a near-spherical hadronic cascade is produced at the site of interaction, and a neutrino of the same flavor exits at a lower energy. In a charged-current interaction, a hadronic cascade is still produced at the site of the interaction, however a charged lepton of the same flavor as the initial neutrino also leaves a substantial radiative deposition. In the case of electron neutrinos, the resulting electron rapidly deposits its energy near the interaction site, leaving a similar electromagnetic cascade near the interaction site. In the case of muon neutrinos, the resulting muons may travel multi-kilometer-scale distances before decaying. These muons interact with the material along its path and emit Cherenkov radiation as well as radiation from Bremsstrahlung, pair production and photo-nuclear interactions. The result is a long track-like radiative signature. Lastly, we also note the radiative morphology of taus may appear similar to either tracks or cascades. Tau particles produced by tau neutrino interactions inside the detector typically do not leave the detector before decaying in an electromagnetic cascade, producing a characteristic 'double bang' morphology with spherical photon depositions centered both at the interaction and decay points. In cases where the tau only traverses a short distance compared to the inter-string spacing, these separate depositions can overlap to mimic a single cascade. However, taus may also decay to muons, leaving behind track-like signatures.

In addition to astrophysical neutrinos, IceCube observes a dominating background of atmospheric cosmic-ray muons and neutrinos, produced in collimated bundles by cosmic-ray air showers. These atmospheric bundles can contain many overlapping muons, resulting in track-like signatures with higher energies and larger radii compared to those of single neutrino-induced muons. In practice, the signatures of atmospheric muons are difficult to distinguish from those of neutrino-induced muons, constituting the largest background. Additionally, atmospheric neutrinos are individually indistinguishable from astrophysical neutrinos, and thus represent the majority of observed IceCube neutrinos.

The analyses of this work use the same IceCube data sets, a combination of track-based and cascade-based selections of IceCube events that have been used previously for other searches \citep{point_source_selection, gp_2023, Combined_PS_cascade_2025}. The track-based dataset consists of twelve years of data between 2011 and 2023. As tracks may initially interact outside of the detector, this event selection has the advantage of a larger effective area. Further, due to their long lever arm, the point resolution is sub-degree at 10 TeV \citep{Aartsen_2020}. These well-resolved tracks that traverse the entire detector volume are known as through-going tracks. The benefit of a through-going track selection is strongest in the northern sky, where the Earth shields the dominating background of atmospheric muons \citep{point_source_selection}. In the southern sky, this strategy cannot be used, and instead cuts are made on energy to reduce the atmospheric background. To complement the through-going track selection, we also used a twelve-year selection of cascade events \citep{gp_2023}. These events must start near the detector, leading to a lower effective area. Additionally, owing to the radiative morphology of cascades, these events are associated with a larger angular uncertainty. However, cascades are easily distinguishable from the background of atmospheric muons, allowing samples to extend to lower energies while limiting background contamination. The result is a general improvement in analysis sensitivity in the southern sky relative to the through-going track-based selection.

\section{Analysis Methodologies}
\label{Sec4}

In this work, we perform unbinned maximum likelihood analyses to test the significance of proposed astrophysical neutrino source signals. This general likelihood formalism has been used in previous works, including an extension to include a temporal observable \citep{Braun_2008,Braun_2010}. For one search, outlined in Section \ref{Sec6.2}, we use a further extension to include contributions to the likelihood from multiple sources stacked together, as employed in previous IceCube stacking analyses \citep{Aartsen_2017_2lac_stacking}. For the full details of the analysis methodologies, see Appendix \ref{AppA}.

\subsection{Significance}
\label{Sec4.1}

To characterize the significance of a proposed astrophysical neutrino source, we define the test statistic, $\textrm{TS}$, as, 
\begin{equation}
\textrm{TS} = 2\left[\ln\mathcal{L}(\hat{n}_{s}, \hat{\gamma}, \hat{f}_{\textrm{threshold}}, \hat{T}_{\textrm{lag}} ) - \ln\mathcal{L}( n_{s} = 0  )\right].
\end{equation}
Here, $\hat{n}_{s}$, $\hat{\gamma}$, $\hat{T}_{\textrm{lag}}$ and $\hat{f}_{\textrm{threshold}}$ are the best-fit parameters that characterize the signal hypothesis. $\hat{n}_s$, the best-fit number of neutrinos emitted by the source, and $\hat{\gamma}$, the best-fit power law spectral index of the source, are free parameters found by maximizing the likelihood. $\hat{T}_{\textrm{lag}}$, the offset between the temporal model and the neutrino data, and $\hat{f}_{\textrm{threshold}}$, the minimum flux threshold of the temporal model, are treated either as free parameters or fixed to some chosen value depending on the specific details of the search, as outlined in Sections \ref{Sec5} and \ref{Sec6}. Larger values of $\textrm{TS}$ indicate a larger statistical preference for the signal hypothesis.

The significance of a given analysis can be found by comparing the observed test statistic value $\textrm{TS}_{\textrm{obs}}$ with the distribution of test statistic values under the null hypothesis $\textrm{TS}_{\textrm{bkg}}$. As the observed event rates are essentially constant with right ascension, the $\textrm{TS}_{\textrm{bkg}}$ can be found by conducting pseudo-experiments on new realizations of our data where the arrival times, and correspondingly the right ascension values, have been randomized uniformly over the detector uptime. The $p$-value is then given by the fraction of $\textrm{TS}_{\textrm{bkg}}$ that exceed $\textrm{TS}_{\textrm{obs}}$:
\begin{equation}
p_{\textrm{local}} = 1-\textrm{cdf}(\textrm{TS}_{\textrm{bkg}}|\textrm{TS}_{\textrm{obs}}).
\end{equation}

To assess analysis performance, we perform additional pseudo-experiments by injecting a simulated signal hypothesis following a specific spectral assumption, $\gamma$, at variable signal neutrino intensities, $n_{inj}$. We define the $90\%$ sensitivity flux as the signal intensity for which of $90\%$ of simulated signal pseudo-experiments fit a test statistic that exceeds the median of the $\textrm{TS}_{\textrm{bkg}}$ distribution. In the event of a non-detection, we define the 90$\%$ confidence-level upper limits as the signal intensity for which $90\%$ of simulated signal pseudo-experiments exceed $\textrm{TS}_{\textrm{obs}}$. The details of these calculations, as well as other calculations to characterize analysis performance, can be found in Appendix \ref{AppA}.

\subsection{Accounting for the Galactic Diffuse Emission}
\label{Sec4.2}

As the sources considered in this work lie along the the Galactic plane, we cannot exclude contributions from the diffuse Galactic neutrino flux potentially associated with cosmic-ray interactions with the interstellar medium. As this signal is extended over a large spatial region and time-independent, our time-dependent point source searches are only minimally impacted. However, to account for this potential background contamination, especially in the case of the stacked search, diffuse Galactic emission is treated as an additional background to our tested XRB populations. For each randomized background pseudoexperiment, a number and energy distribution of events corresponding to the previously best-fit Galactic flux following the Fermi-$\pi^0$ model is injected \citep{gp_2023, pi0_model_paper}. To prevent overcounting, the same number of events (as a function of declination and energy) is removed from the other randomized data.

This is a conservative approach, as some fraction of the observed Galactic neutrino emission may originate from XRBs. Modeling the Galactic plane emission in this manner raises the background test statistic distribution, which worsens sensitivity by ~10-20\% per-source and as much as 150\% near the Galactic center. The full per-source sensitivities can be found in Figure \ref{fig:gp_nogp_sens}. This approach also explicitly assumes the best-fit Fermi-$\pi^0$ model is a true and complete description of the Galactic diffuse neutrino emission, and does not explore how alternate model assumptions may affect the data. However, failing to include a model of the Galactic plane in the description of the background can lead to false positives, where neutrino emission due to the Galactic diffuse background is mistaken for point-source emission from the XRB catalog. Comparing two sets of background-only pseudo-experiments with and without injecting the Galactic plane model, evidence for neutrino emission from XRBs was found at the $3\sigma$ level in 2\% of pseudo-experiments where the Galactic plane was injected. In order to be conservative, all $\textrm{TS}$ and significances presented are with respect to a background including the injected Galactic neutrino flux.

\section{Model-Motivated Search Results}
\label{Sec5}

\subsection{Source Selection}
\label{Sec5.1}

Recently, leptohadronic modeling has been applied to describe the multiwavelength emission of a selection of black-hole X-ray binaries \citep{Kantzas_2020, Kantzas_2023}. A linkage between the accelerated particle spectra around the accretion disk and corona and the loaded material within the jet is assumed based on previous studies \citep{xrb_jet_article}. These models provide predictions for the expected neutrino fluence during the jet active state. Assuming a $10\%$ jet duty cycle, and comparing to IceCube search sensitivity for a synthetic light curve with a comparable neutrino-active state, we find only five sources have neutrino flux predictions within four orders of magnitude of IceCube's search sensitivity. The chosen duty cycle is intended as a representative benchmark for intermittent jet activity observed within this source sample. This selection is largely sensitive to the distance and power of each source, and otherwise assumes that neutrino production is closely correlated with gamma-rays (production of the jet), or is closely coupled with the accretion timescale and variation traced by X-rays. We list these sources with relevant properties in Table \ref{tab:selected_src}.

\begin{table*}[thb]
\begin{center}
\caption{Properties for the Five Sources Selected by Their Predicted Neutrino Flux.}
\begin{tabular}{c c c c c c c c c }
\hline \hline
Source Name & Dec. [$^\circ$] & R.A. [$^\circ$] & Binary Period & $M_\odot$ & Long-Term Monitoring \\
\hline 
MWC 656 & 44.72 & 340.73 &  60.4 days & $3.8-6.9$  & Fermi\\
Cygnus X-3 & 40.95 & 308.11 & 4.8 hours & $8-14$  & Fermi, MAXI, Swift \\
Cygnus X-1 & 35.20 & 299.59 & 5.6 days & $21\pm2.0$  & Fermi, MAXI, Swift \\
MAXI J1836-194 & $-19.32$ & 278.93  & $<$ 4.9 hours & $7.5-11$  & Fermi, MAXI, Swift \\
V4641 Sagittarii & $-25.43$ & 274.84 & 2.8 days & $6.4\pm0.6$  & Fermi, MAXI, Swift \\
\hline \hline
\end{tabular}
\label{tab:selected_src}
\tablecomments{We provide positions, binary system periods, compact object masses in terms of the solar mass, $M_\odot$, and the general public availability of light curves from several monitoring satellites. This information for MWC 656 \citep{mwc656_period_mass},  Cygnus X-3 \citep{cygx3_mass,cygx3_period}, Cygnus X-1 \citep{cygx1_mass,cygx1_period}, MAXI J1836-194 \citep{maxi_j1836_194} and V4641 Sagittarii \citep{v4641_sgr_period_mass} have been referenced from the literature.}
\end{center}
\end{table*}

As large uncertainties may be associated with the hadronic energy spectra present or best fit in modeling, we view these five sources as target-of-opportunity X-ray binaries. We collect MAXI 2--10 keV soft X-ray data \citep{Mihara_2022}, Swift 15--50 keV hard X-ray data \citep{Krimm_2013}, and available Fermi-LAT light curves between for the low-energy 0.1--0.8 GeV and high-energy 0.8--10 GeV bands \citep{Abdollahi_2023}, for all sources where available. Our intention is to test for potential correlations between a neutrino signal and accretion or jet activity by utilizing each light curve to form temporal likelihood PDFs. In essentially all cases, we note a characteristic timescale for the modulation of X-ray data. We estimate this time range for each source as the scale of one accretion cycle.

We note that this sample of black-hole X-ray binaries includes MWC 656. However, the presence of a black hole within this binary has recently been called into question \citep{MCW6562023,MCW6562025}. Nevertheless, we include it in our sample following the predictions of \citet{Kantzas_2023}. We also note that while 2--10 keV data are available for MWC 656, in the absence of detailed background modeling, the raw light curve includes detector artifacts rendering it unsuitable for this analysis \citep{Mihara_2022}. Therefore, we do not consider a soft X-ray correlation for MWC 656. 

\subsection{Multi-Wavelength Analyses}
\label{Sec5.2}

With each light curve, we use equal time bins to create time-averaged bin measurements. If data is not present during a time period, linear interpolation is performed. The resulting temporal distribution for each light curve is then used in a separate individual source analysis for each of the five sources, as outlined in Appendix \ref{AppA.1}. Here, the bounds of the free parameter $T_{\textrm{lag}}$ are set either by the assumed scale of the accretion cycle for X-ray light curves or to a smaller range of $\pm50$ days for gamma-ray data. In the latter case, we assume that gamma-ray emission is likely to trace jet formation, and do not expect a large delay between this event and neutrino production. The parameter $f_{\textrm{threshold}}$ is not fit and instead fixed to zero, as we assume a direct correlation between light curve variability and neutrino production. We describe this temporal model as the `linear interpolation' model. 

In a second set of analyses, we examine each light curve, and note that both X-ray and gamma-ray data exhibit both high and low-intensity states. While it is possible that neutrino production directly correlates with and is attenuated by this variability, it is also possible that neutrinos are only produced during threshold processes (e.g. the production of a jet, a transition in the type of turbulence present in the accretion flow). To correlate only with the flux associated with these high-state periods, we select a flux threshold for each light curve, $f_{\textrm{threshold}}$, to distinguish low-state or quiescent emission from high-state or flaring emission. We again assume the bounds on $T_{\textrm{lag}}$ described previously. We describe this temporal model as the `baseline-shifted' model. We collected 17 light curves across the selected sources, testing each using both the `linear interpolation' and `baseline-shifted' models, resulting in 34 total multi-wavelength analyses.

We provide an example of the constructed temporal PDFs for MAXI J1836-194 in Figure \ref{fig:temp_mod_maxi}. The temporal PDFs used for the four other sources are provided in Appendix \ref{AppB} with Figure \ref{fig:all_src_temp_mods}. The parameters relevant to each search and temporal PDF are described in Table \ref{tab:search_params} within Appendix \ref{AppB}.

\begin{figure}[tb]
\centering
\includegraphics[width=0.85\linewidth]{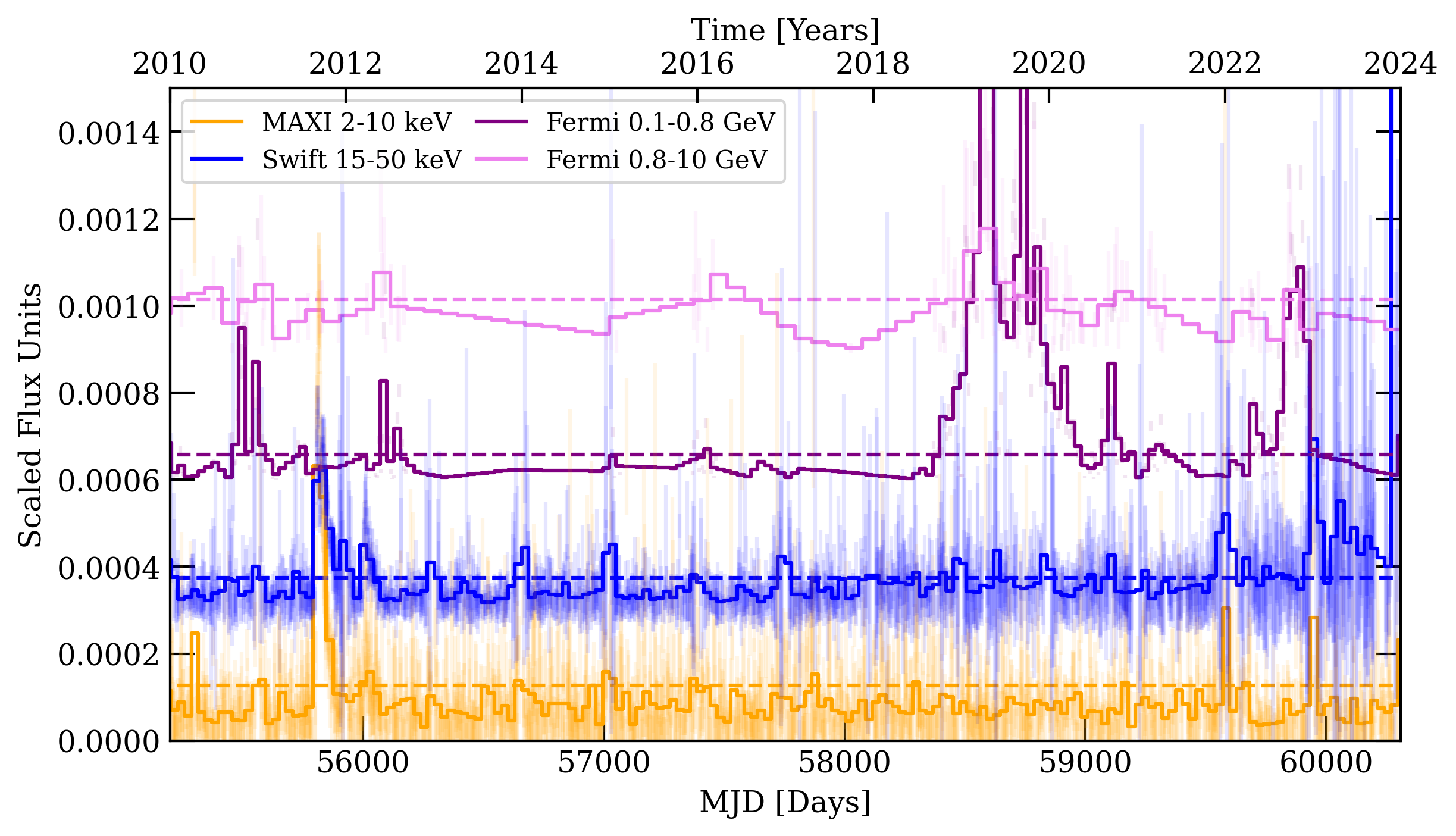}
\caption{Scaled temporal PDFs for MAXI J1836-194. In this plot, we provide normalized temporal PDFs constructed from MAXI, Swift and Fermi-LAT public light curves. The original data and flux uncertainties are scaled by the normalization constant and plotted in the same color with a higher transparency as each PDF. We also plot a line indicating the relative threshold value assumed in the construction of each baseline-shifted temporal PDF. To allow for comparison, each subsequent PDF, data set and threshold is offset by a constant amount.}
\label{fig:temp_mod_maxi}
\end{figure}

\subsection{Periodic Analyses}
\label{Sec5.3}

Each of our five selected sources also has a well-characterized orbital period. In the systems of this study, binary activity modulates the multi-wavelength emission on timescales shorter than the accretion timescale, typically of order days. We therefore perform time-dependent analyses testing for neutrino emission modulated at the orbital period of each system. For this search, we construct a periodic temporal PDF consisting of two flux states per orbit with a 50$\%$ duty cycle, corresponding to alternating high- and low-emission phases represented by a repeating square-wave template. The relative phase between the template and the data is scanned over a lag range spanning one half-period, which fully samples the unique phase space of the adopted symmetric template.

\subsection{Results}
\label{Sec5.4}

We find that our most significant result across all analyses comes from the baseline-shifted multi-wavelength analysis with MAXI data, for MAXI J1836-194, with a local $p$-value of 0.04 (1.82$\sigma$ significance). After accounting for the look-elsewhere effect from all multi-wavelength and periodic analyses for each source, the global $p$-value is 0.63. This result is summarized in Table \ref{tab:selected_src_res}. We provide the full best-fit results and upper limits for all multi-wavelength analyses in Table \ref{tab:selected_results} and for all periodic analyses in Table \ref{tab:periodic_results}, both found within Appendix \ref{AppB}.

\begin{table*}[thb]
\begin{center}
\caption{The Most Significant Result of the Model-Motivated Search.}
\begin{tabular}{c c c c c c c c c }
\hline \hline
Temporal Model & Source Name & Instrument & TS & $\hat{n}_s$ & $\hat{\gamma}$ & $\hat{T}_{\textrm{lag}}$ (days) & Local $p$-value (Sig.) & Global $p$-value\\ \hline 
Baseline-Shifted & MAXI J1836-194 & MAXI & 13.33 & 9.81 & 2.03 & $-80.0$ & 0.04 (1.82$\sigma$) & 0.63 \\
\hline \hline
\end{tabular} 
\tablecomments{Here, we provide the best-fit parameters, $\hat{n}_s$, $\hat{\gamma}$ and $\hat{T}_{\textrm{lag}}$, as well as the local and global $p$-values for the baseline-shifted multi-wavelength analysis for MAXI J1836-194 using MAXI data. The excess is not significant after accounting for all analyses performed during the model-motivated search.}
\label{tab:selected_src_res}
\end{center}
\end{table*}

\begin{figure}[tb]
\centering
\includegraphics[width=0.85\linewidth]{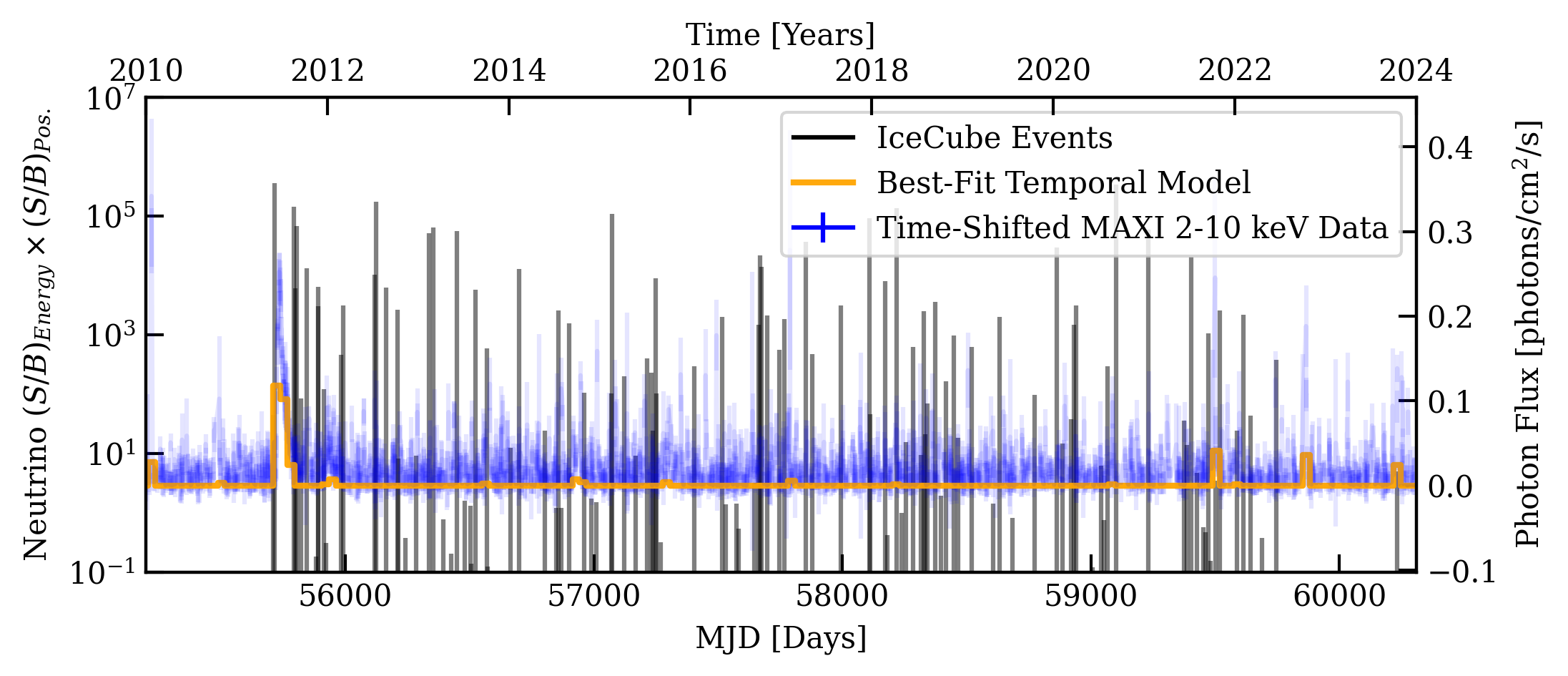}
\caption{A comparison of the temporal model tested for MAXI J1836-194 and MAXI 2-10 keV data with the relative signal weight of IceCube events. In this plot, we provide the MAXI 2-10 keV data with flux uncertainties in blue along with the baseline-shifted temporal model constructed from this data in orange. In both cases, these time series are shifted by the best-fit lag, $T_{\textrm{lag}}$. In gray, we plot the product of spatial and energy relative signal-to-background probability weights.    }
\label{fig:maxi_temp_comp}
\end{figure}

To further examine the time-dependence of this best-fit result, we compare our temporal model, MAXI data, and the relative signal weight to background weight of observed IceCube events in Figure \ref{fig:maxi_temp_comp}.

\section{Variability-Selected Search Results}
\label{Sec6}

\subsection{Source Selection}
\label{Sec6.1}

In addition to selecting sources based on predicted neutrino emission, we performed another set of searches on a wider catalog intended to capture as many potentially neutrino-emitting XRBs as possible. Assuming X-ray and neutrino emission are correlated, there are two criteria that need to be satisfied. First, the XRBs must be bright in X-rays in order to produce neutrinos. Second, they must exhibit some measure of variability in time. This second criteria is to ensure the neutrino emission from the XRBs is distinguishable from the time-independent neutrino emission of the Galactic plane, as previously identified by IceCube \citep{gp_2023}. This variability is assumed to be related to a transition in the accretion flow and potential jet formation, generally occurring on shorter timescales than that of the IceCube observation time.

The selection looks at all XRBs observed by the Swift/BAT Hard X-ray Transient Monitor \citep{Krimm_2013}, which provides X-ray light curves for all sources binned at a 1 day cadence. Then, for each source, two variables are computed to characterize the source strength and variability, as defined by Swift. The first is the scaled variability index, constructed to quantify the intrinsic variability of persistent sources. It is defined as:

\begin{equation}
V =  \left (\sum\frac{(F_i - F_{avg})^2}{(\sigma_i^2 + \sigma_{i,sys}^2)}\right) / (N - 1)
\end{equation}
where $F_i$ are the individual per-bin X-ray flux measurements, $F_{avg}$ is the weighted average flux over the entire light curve, $\sigma_i$ and $\sigma_{i,sys}$ are, respectively, the statistical and systematic errors on each flux measurement and N is the total number of measurements.

The second variable, normalized excess variance, is constructed to identify sources with extreme outbursts, and is defined as:

\begin{equation}
    F_{var} = \sqrt{\frac{\sum(F_i - F_{avg})^2}{(N-1)F^2_{avg}} - \frac{(\sigma_i^2 + \sigma_{i,sys}^2)}{NF^2_{avg}}}
\end{equation}

Cuts are placed on these two values ($F_{var}$ $\geq$ 10 and $V$ $\geq$ 2) to select the sources whose light curves exhibit strong, variable flaring periods, which should correspond to those with neutrino emission identifiable above the time-independent Galactic plane emission. 

\begin{figure}
    \centering
    \includegraphics[width=0.9\linewidth]{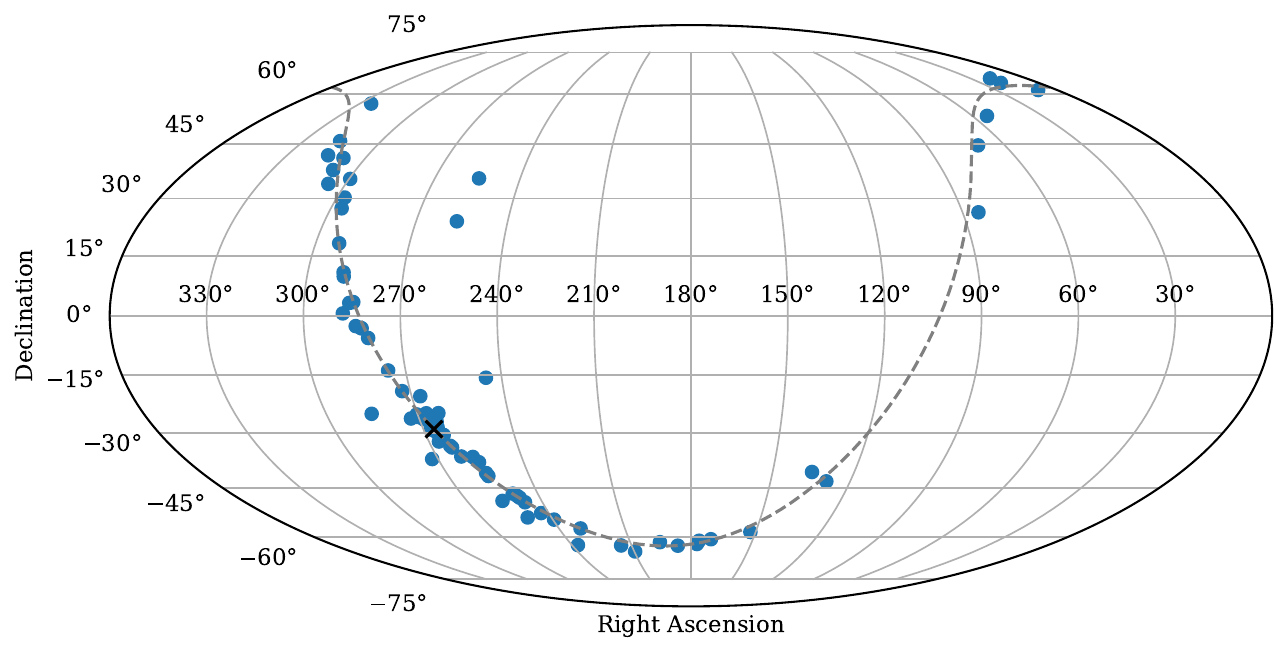}
    \caption{A map of all 75 Swift hard X-ray XRBs selected by the variability-selected catalog. The Galactic plane (dashed gray line) and Galactic center (black cross) are shown for comparison.}
    \label{fig:skymap}
\end{figure}

In order to eliminate potential noise from the light curves, they are processed using the Bayesian Blocks algorithm \citep{bayesianblocks}, which creates the optimal segmentation of a given set of time series data based on a selected prior which characterizes the preference for the algorithm to merge two neighboring bins. Using the single-parameter geometric prior as outlined in \citep{bayesianblocks}, we use a prior value of $\mathrm{ncp\_prior}=-\log(\gamma)=10$, chosen to produce light curves that eliminate noise without washing out the desired X-ray variability. Finally, sources without any active bins during the data-taking period are eliminated. This results in a final catalog of 75 sources, shown in equatorial coordinates in Figure \ref{fig:skymap}.

\subsection{Individual Source Analyses}
\label{Sec6.2}

An individual source analysis is performed on each object selected for this search, as outlined in Appendix \ref{AppA.1}. The Bayesian Blocks light curve is used to define the temporal PDF of expected neutrino emission. As in the earlier model-motivated search, the temporal PDF is defined by two additional parameters: an offset between the neutrino and X-ray data, $T_{\textrm{lag}}$, and an X-ray flux threshold, $f_{\textrm{threshold}}$, below which the source is assumed not to emit neutrinos. For these individual source analyses, $T_{\textrm{lag}}$ is left free and constrained to $\pm7$ days. The flux threshold, $f_{\textrm{threshold}}$ is additionally left free. 

\subsection{Stacked Population Analyses}
\label{Sec6.3}

Even in the absence of neutrino emission from any individual source, it is possible to still identify neutrino emission from the catalog as a whole. To account for this possibility, we performed two more analyses stacking together all 75 sources in a stacked population analysis, as outlined in Appendix \ref{AppA.2}, assuming that each source contributes according to a weight parameter $w_j$ which describes the assumed relative fraction of the total catalog neutrino emission assigned to each source. Two weights are used; the first tests the hypothesis that each source contributes according to its average X-ray flux $F_{avg}$, and is referred to as flux weighting. The second weighting scheme, chosen to represent an equal-flux alternative, tests the hypothesis that all X-ray binaries emit equally, as is referred to as equal weighting. For the stacked population analyses, the $T_{\textrm{lag}}$ and $f_{\textrm{threshold}}$ parameters are fixed at zero with respect to the Swift light curve, and only $n_s$ and $\gamma$ are fit for in the likelihood maximization.

\subsection{Results}
\label{Sec6.4}

The full results for the individual source analyses are presented in Table \ref{tab:sourceresults} in Appendix \ref{AppB}. The most significant source was IGR J19140+0951, with a local $p$-value of 0.009 (2.35$\sigma$).  When accounting for the look-elsewhere effect from testing a catalog of 75 sources, the resulting global $p$-value is 0.503. Results and 90\% confidence level upper limits are placed on each individual source assuming emission following a spectrum of E$^{-2}$ or E$^{-3}$ , as shown in Figure \ref{fig:individual_uls} in Appendix \ref{AppB}.

\begin{figure}
    \centering
    \includegraphics[width=0.9\linewidth]{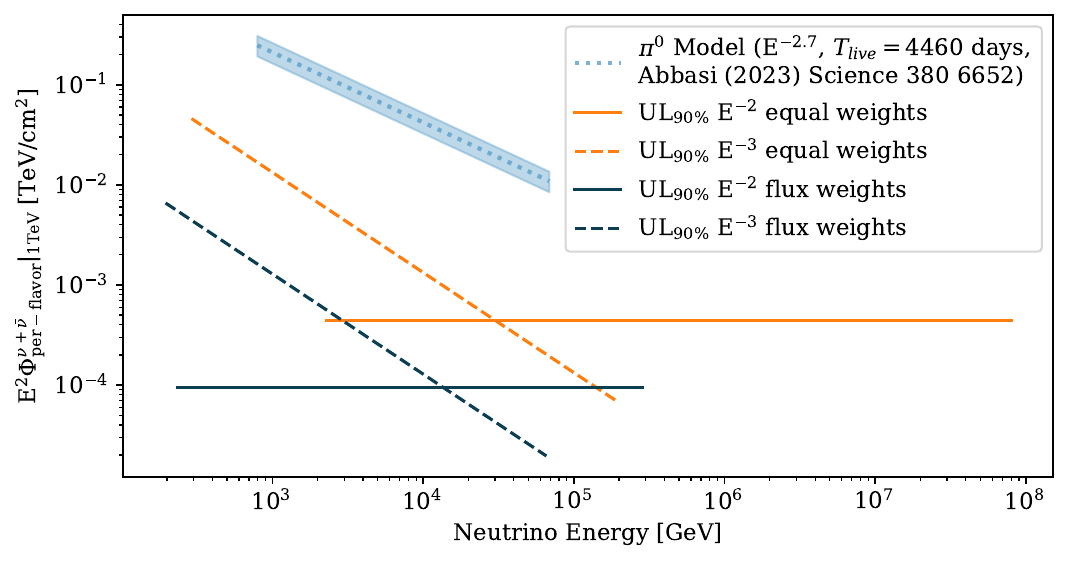}
    \caption{The time-integrated stacked population analyses per-flavor $\nu+\bar{\nu}$ upper limits for the variability-selected search for spectral indices of $\gamma=2$ (solid) and $\gamma=3$ (dashed) under the equal weighting (orange) and flux weighting (dark blue) hypotheses. The diffuse neutrino flux from the Galactic plane, shown in the dashed light blue line, is given by the best-fit neutrino flux from the $\pi^0$ model (\cite{gp_2023}) integrated over twelve years of livetime.}
    \label{fig:ulplot}
\end{figure}

For the stacked population analyses, neither choice of weight hypothesis results in any significant evidence of neutrino emission. The most-significant hypothesis was the equal weights hypothesis, with a corresponding local $p$-value of 0.258. When accounting for the look-elsewhere effect of testing two independent choices of weighting, the global $p$-value becomes 0.438. The best fit parameters for both hypotheses are presented in Table \ref{tab:stacking_results}, and the corresponding upper limits are presented in Figure \ref{fig:ulplot} alongside a comparison to the best-fit Galactic plane neutrino emission model from \citet{galactic_plane}. The 75 sources, when weighted according to the equal and X-ray flux scenarios can explain no more than 3\% of the total Galactic neutrino flux at 10 TeV. Note that, as each XRB has a temporal emission structure defined by its X-ray light curve, it is not possible to define a unique instantaneous neutrino flux for these sources. Therefore, this figure should be interpreted as the upper limits on the total emission of the stacked population over all twelve years of livetime as compared to the total diffuse emission of the Galactic plane during the same time period.

\begin{table}
\begin{center}
\caption{Results of the Stacked Population Analyses for Each Weight Hypothesis.}
\begin{tabular}{ccccccc}
\hline \hline
Weight & TS & $\hat{n}_s$ & $\hat{\gamma}$ & $p_{local}$ & UL$^{90\%}_{E^{-2}}$ & UL$^{90\%}_{E^{-3}}$\\
\hline
Flux & 0.0 & 0.0 & 1.25 & 0.680 & $1.26\times10^{-4}$ & $1.99\times10^{-3}$ \\
Equal & 3.49 & 51.23 & 2.31 & 0.258 & $4.39\times10^{-4}$ & $1.33\times10^{-2}$\\
\hline \hline
\end{tabular}
\tablecomments{Shown are the TS value, best-fit parameters $\hat{n}_s$ and $\hat{\gamma}$, the associated local $p$-value, and the 90\% CL time-integrated upper limits for spectral indices $\gamma=2$ and $\gamma=3$. Upper limits are given in units of TeV/cm$^2$ at 1 TeV.}
\label{tab:stacking_results}
\end{center}
\end{table}

Finally, when comparing the stacked population results to the individual source results, there does not seem to be a correlation between the flux weight given to each source and the emission significance. Further, for computational reasons, the choice of $f_{\textrm{threshold}}=0$ and $T_{\textrm{lag}}=0$ in the stacked search was made \textit{a priori}, which do not correspond to the individual best-fit results for the majority of the 75 sources. This could contribute to the lack of significance from these sources, and future stacking studies will need to address this issue, potentially by testing multiple choices of $f_{\textrm{threshold}}$ and $T_{\textrm{lag}}$ or allowing these parameters to float free in the likelihood fit.

\section{Conclusion}
\label{Sec7}

In this work we have searched for time-dependent Galactic neutrino emission from two selections of X-ray binaries with twelve years of IceCube track and cascade data. In the first search, we investigated the available multi-wavelength data for five sources with predicted neutrino fluxes within several orders of magnitude of IceCube's sensitivity. We constructed and tested temporal PDFs that reflected the cyclic nature of the XRB accretion cycle. Additionally, we performed time-dependent analyses using the binary periodicity of each system. The most significant result of this model-motivated search was the baseline-shifted analysis with MAXI data for the source MAXI J1836-194, with a local $p$-value of 0.04 (1.82$\sigma$ significance), corresponding to a global $p$-value of 0.63 after accounting for all multi-wavelength and periodic analyses across the five sources. In a second search, we focused more broadly on a larger set of 75 variable X-ray binaries observed with Swift. We tested the correlation of neutrino data with these hard X-ray light curves, which is commonly expected in models of XRB jet formation. Individual source analyses were performed, as well as stacked population analyses assuming both equal relative emission between sources and a relative weighting based on the time-averaged Swift X-ray flux. The most significant individual source was IGR J19140+0951, with a local $p$-value of 0.009 (2.35$\sigma$ significance) corresponding to a global $p$-value of 0.503 after accounting for all 75 sources. The most significant stacked population analysis was for the equal weighting scheme, with a local $p$-value of 0.258 (0.65$\sigma$ significance) corresponding to a global $p$-value of 0.438 (0.16$\sigma$ significance) after accounting for the two weighting schemes.

We note that the selection of X-ray binaries for the variability-selected search was relatively flux complete and approximately representative of the expected flux from the general Galactic XRB population. Given the upper limits on the stacked population observations in Figure \ref{fig:ulplot}, it seems unlikely that X-ray binaries could contribute substantially to the observed Galactic neutrino excess under the assumption that their X-ray and neutrino emission is correlated. However, if X-ray binaries do not emit neutrinos in correlation with their X-ray emission, then there could still be a substantial contribution to the Galactic neutrino excess from a population of XRBs not considered in this work. Additionally, X-ray bright objects are expected to be only a small fraction of the entire XRB population \cite{Corral_Santana_2016}. Sources may exhibit quiescence for an extended period, while having been active in the past. In this way, previously active XRBs may have produced a substantial flux of cosmic rays, remaining in the galaxy and ultimately contributing to the Galactic diffuse flux after interaction. 

In the future, more sensitive searches may still reveal X-ray binaries as dimmer neutrino sources, in line with the predictions of \citet{Kantzas_2023}. Next-generation neutrino detectors, in particular IceCube-Gen2, will be able to improve neutrino source sensitivity by a factor of 5 \citep{Icecube_Gen2}. Such an improvement in sensitivity will provide better constraints on neutrino emission models from XRBs, as demonstrated by \citet{Abbasi_2022_xrbs}. 

An observation of time-dependent neutrino emission could provide insight into the connection between the disk-jet system and particle acceleration. Cosmic rays may interact along the path of the jet or in proximity of the accretion disk. The production of high-energy neutrinos reflects the underlying environments within these regions. Future resolution of time-variable emission would provide a unique view of the relation between hadronic particle acceleration and variation of the magnetohydrodynamic state. This physical picture is broadly relevant, and may also have implications for neutrino production within slow-time-varying active galactic nuclei. 

While this source class may not explain the Galactic neutrino flux, future work may probe alternate source classes as potential contributors. Additionally, further modeling and tests of the diffuse Galactic flux produced from cosmic-ray interactions will also help to unfold the origins of Galactic neutrinos.

\begin{contribution}
    The work presented in this article is based on significant contributions by Bennett Brinson, Dhiti Doddamreddy, Alina Kochoki, and Steve Sclafani. It is based on data collected by the IceCube collaboration who designed, constructed and now operates the IceCube Neutrino Observatory. Data processing and calibration, Monte Carlo simulations of the detector and of theoretical models, and preparation and validation of the data samples were carried out through coordinated efforts across the collaboration. The collaboration approved the scientific results and was involved in preparing the manuscript.
\end{contribution}

\section*{Acknowledgments}
The authors gratefully acknowledge the support from the following agencies and institutions:
USA {\textendash} U.S. National Science Foundation-Office of Polar Programs,
U.S. National Science Foundation-Physics Division,
U.S. National Science Foundation-EPSCoR,
U.S. National Science Foundation-Office of Advanced Cyberinfrastructure,
Wisconsin Alumni Research Foundation,
Center for High Throughput Computing (CHTC) at the University of Wisconsin{\textendash}Madison,
Open Science Grid (OSG),
Partnership to Advance Throughput Computing (PATh),
Advanced Cyberinfrastructure Coordination Ecosystem: Services {\&} Support (ACCESS),
Frontera and Ranch computing project at the Texas Advanced Computing Center,
U.S. Department of Energy-National Energy Research Scientific Computing Center,
Particle astrophysics research computing center at the University of Maryland,
Michigan State University,
Astroparticle physics computational facility at Marquette University;
Belgium {\textendash} Funds for Scientific Research (FRS-FNRS and FWO),
FWO Odysseus and Big Science programmes,
and Belgian Federal Science Policy Office (Belspo);
Germany {\textendash} Bundesministerium f{\"u}r Forschung, Technologie und Raumfahrt (BMFTR),
Deutsche Forschungsgemeinschaft (DFG),
Helmholtz Alliance for Astroparticle Physics (HAP),
Initiative and Networking Fund of the Helmholtz Association,
Deutsches Elektronen Synchrotron (DESY),
and High Performance Computing cluster of the RWTH Aachen;
Sweden {\textendash} Swedish Research Council,
Swedish Polar Research Secretariat,
National Academic Infrastructure for Supercomputing in Sweden (NAISS),
and Knut and Alice Wallenberg Foundation;
European Union {\textendash} EGI Advanced Computing for research;
Australia {\textendash} Australian Research Council;
Canada {\textendash} Natural Sciences and Engineering Research Council of Canada,
Calcul Qu{\'e}bec, Compute Ontario, Canada Foundation for Innovation, WestGrid, and Digital Research Alliance of Canada;
Denmark {\textendash} Villum Fonden, Carlsberg Foundation, and European Commission;
New Zealand {\textendash} Marsden Fund;
Japan {\textendash} Japan Society for Promotion of Science (JSPS), Ministry of Education, Culture, Sports, Science and Technology (MEXT), and Institute for Global Prominent Research (IGPR) of Chiba University;
Korea {\textendash} National Research Foundation of Korea (NRF);
Switzerland {\textendash} Swiss National Science Foundation (SNSF).

\appendix
\section{Unbinned Maximum Likelihood Methods}
\label{AppA}

\subsection{Individual Source Analyses}
\label{AppA.1}

In the first type of analysis, used in all the model-motivated search analyses in Section 5 and the variability-selected search analyses in Section 6.2, we search for neutrino emission from an individual source location. Assuming two datasets, we define $k$ as an index over either selection, where $k$ may take the value 1 or 2 for our track and cascade sets. The total number of events in either dataset $k$ is defined as $N_{k}$, where each event within the dataset is indexed by the value $i$. For each event, we define the log-likelihood contribution in terms of spatial, energy and temporal observables.

\begin{equation}
\begin{aligned}
\ln \mathcal{L}(n_s, \gamma, f_{\textrm{threshold}}, T_{\textrm{lag}})
  &= \sum_{k=1}^{2} \sum_{i=1}^{N_k}
     \ln \Bigg[
       \frac{n_s \, \alpha_k}{N_k}
         S_{ik}^{\text{space}}(\vec{x}_{ik}, \sigma_{ik}, \vec{x}_{\textrm{source}}) \,
         S_{ik}^{\text{energy}}(E_{ik} \mid \gamma) \,
         S_{ik}^{\text{time}}(t_{ik} \mid f_{\textrm{threshold}},T_{\textrm{lag}} ) \\
  &\qquad + \left(1 - \frac{n_s \, \alpha_k}{N_k}\right)
         B_{ik}^{\text{space}}(\vec{x}_{ik}) \,
         B_{ik}^{\text{energy}}(E_{ik}) \,
         B_{ik}^{\text{time}}(t_{ik})
     \Bigg].
\end{aligned}
\end{equation}

Here, the spatial signal PDF, $S_{ik}^{\text{space}}$ is defined as a Gaussian distribution determined by the event reconstructed direction $\vec{x}_{ik}$ and angular uncertainty $\sigma_{ik}$ relative to the assumed source location $\vec{x}_{\textrm{source}}$. The energy signal PDF $S_{ik}^{\text{energy}}$, a function of reconstructed energy, $E_{ik}$, represents the observable reconstructed energy distribution under the assumption of a power-law energy distribution of spectral index $\gamma$ from the source ($\propto E^{-\gamma}$). The temporal signal PDF, $S_{ik}^{\text{time}}$, represents the expected neutrino intensity as a function of reconstructed event arrival time, $t_{ik}$. The distribution of this temporal PDF is modeled after either multiwavelength data or source periodicity in the case of the multi-wavelength search and hard X-ray data in the case of the variability-selected search. Corresponding background PDFs have been described in previous works \citep{Braun_2008, Braun_2010}.

The likelihood is maximized to obtain the best-fit number of signal events $n_{s}$, spectral index $\gamma$, as well as two introduced free parameters related to the temporal PDF, $T_{\textrm{lag}}$ and $f_{\textrm{threshold}}$. $T_{\textrm{lag}}$ is a relative time offset between the temporal signal model and neutrino data. A positive $T_{\textrm{lag}}$ corresponds to the temporal model shifted forward relative to the observed event data. The minimum flux threshold $f_{\textrm{threshold}}$ is a flux threshold relative to the normalized temporal PDF. Only the weight of the temporal PDF in excess of this threshold is assumed in any correlation. Leaving this as a free parameter allows for tests of only 'flaring' or episodic activity higher in expected intensity.

To characterize the significance of a proposed astrophysical neutrino source, we perform a likelihood ratio test, with the null hypothesis specified by $n_s=0$. We define the test statistic, $\textrm{TS}$, as, 
\begin{equation}
\textrm{TS} = 2\left[\ln\mathcal{L}(\hat{n}_{s}, \hat{\gamma}, \hat{f}_{\textrm{threshold}}, \hat{T}_{\textrm{lag}} ) - \ln\mathcal{L}( n_{s} = 0  )\right].
\end{equation}
Here, $\hat{n}_{s}$, $\hat{\gamma}$, $\hat{T}_{\textrm{lag}}$ and $\hat{f}_{\textrm{threshold}}$ are the best-fit parameters that characterize the signal hypothesis. $\hat{n}_s$ and $\hat{\gamma}$ are free parameters found by maximizing the likelihood, whereas $\hat{T}_{\textrm{lag}}$ and $\hat{f}_{\textrm{threshold}}$ are treated either as free parameters or fixed to some chosen value depending on the details of the specific search, as outlined in Sections 5 and 6. Larger values of $\textrm{TS}$ indicate a larger statistical preference for the signal hypothesis. Each parameter used in the individual source likelihood is described in Table \ref{tab:llh_def}.

\subsection{Stacked Population Analyses}
\label{AppA.2}

In the second type of analysis, employed only for the variability-selected search analyses in Section 6.3, we consider the contribution of a population of $M$ sources, where each source is indexed by $j$. Each source is assumed to contribute a relative weight to the total neutrino signal flux, $w_j$, where $\sum_j w_j=1$. The best-fit result is the total number of signal neutrinos from the population, $n_{s}$, as well as the best-fit spectral index $\gamma$ and temporal parameters. We define the population log-likelihood as,

\begin{equation}
\begin{aligned}
\ln \mathcal{L}(n_s, \gamma, f_{\textrm{threshold}}, T_{\textrm{lag}})
  &= \sum_{k=1}^{2} \sum_{i=1}^{N_k}
     \ln \Bigg[
       \frac{n_s \, \alpha_k}{N_k}
       \sum_{j=1}^{M}
         w_j \,
         S_{ijk}^{\text{space}}(\vec{x}_{ik}, \sigma_{ik}, \vec{x}_j) \,
         S_{ijk}^{\text{energy}}(E_{ik} \mid \gamma) \,
         S_{ijk}^{\text{time}}(t_{ik} \mid f_{\textrm{threshold}},T_{\textrm{lag}} ) \\
  &\qquad + \left(1 - \frac{n_s \, \alpha_k}{N_k}\right)
         B_{ik}^{\text{space}}(\vec{x}_{ik}) \,
         B_{ik}^{\text{energy}}(E_{ik}) \,
         B_{ik}^{\text{time}}(t_{ik})
     \Bigg].
\end{aligned}
\end{equation}

Each parameter used in the stacked likelihood is summarized in Table \ref{tab:llh_def}, with parentheses used to differentiate terms from their individual likelihood counterparts.

\begin{table*}[ht]
\begin{center}
\caption{Definition of Parameters Used in the Individual (Stacked) Likelihood.}\label{tab:llh_def}
\begin{tabular}{@{}ll@{}}
\hline \hline
Symbol & Description \\ \hline
$k$ & Dataset index unique for each season and selection \\
$i$ & Event index within dataset $k$ \\
$j$ & Source index for the stacked likelihood \\
$M$ & Total number of sources in the stacked likelihood \\
$N_k$ & Number of events in dataset $k$ \\
$n_s$ & Total number of signal events \\
$\gamma$ & Signal spectral index \\
$T_{\textrm{lag}}$ & Temporal offset between the temporal model and the neutrino data \\
$f_{\textrm{threshold}}$ & Minimum flux threshold for temporal model \\
$\vec{x}_{source}\ (\vec{x}_j)$ & Direction of source in individual (stacked) likelihood \\
$\vec{x}_{ik}$ & Direction of event $i$ in dataset $k$ \\
$\sigma_{ik}$ & Angular uncertainty of event $i$ in dataset $k$ \\
$E_{ik}$ & Energy of event $i$ in dataset $k$ \\
$t_{ik}$ & Arrival time of event $i$ in dataset $k$ \\
$\alpha_k$ & Fraction of total signal expected in dataset $k$, $\sum_k \alpha_k = 1$ \\
$w_j$ & Relative weight of source $j$ in the stacked likelihood, $\sum_j w_j = 1$ \\
$S_{ik}^{\text{space}}(\vec{x}_{ik}, \sigma_{ik}, \vec{x}_{source})\ (S_{ijk}^{\text{space}}(\vec{x}_{ik}, \sigma_{ik}, \vec{x}_j))$ &
Spatial signal PDF for the individual (stacked) likelihood \\
$S_{ik}^{\text{energy}}(E_{ik} \mid \gamma)\ (S_{ijk}^{\text{energy}}(E_{ik} \mid \gamma))$ &
Energy signal PDF for the individual (stacked) likelihood \\
$S_{ik}^{\text{time}}(t_{ik} \mid f_{\textrm{threshold}},T_{\textrm{lag}})\ (S_{ijk}^{\text{time}}(t_{ik} \mid f_{\textrm{threshold}},T_{\textrm{lag}}))$ &
Temporal signal PDF for the individual (stacked) likelihood \\
$B_{ik}^{\text{space}}, B_{ik}^{\text{energy}}, B_{ik}^{\text{time}}$ &
Background PDFs for space, energy, and time in dataset $k$ \\
\hline \hline
\end{tabular}
\end{center}
\end{table*}

\subsection{Analysis Performance}
\label{AppA.3}

As the observed event rates are essentially constant with right ascension, we are able to generate new background event realizations by randomizing the arrival time of observed data events, which correspondingly randomizes their right ascension values. These background-only pseudo-experiments allow us to construct a distribution of test statistic values under the null hypothesis, $\textrm{TS}_{\textrm{bkg}}$.

To assess analysis performance, we perform additional pseudo-experiments by injecting a simulated signal hypothesis following a specific spectral assumption, $\gamma$, at variable signal neutrino intensities, $n_{inj}$. We define the $90\%$ sensitivity flux as the signal intensity for which of $90\%$ of simulated signal pseudo-experiments fit a test statistic that exceeds the median of the $\textrm{TS}_{\textrm{bkg}}$ distribution. Similarly, the 90\% confidence level upper limit is defines as the signal intensity at which 90\% of simulated signal pseudo-experiments exceed the observed test-statistic value of the real data, $\textrm{TS}_{\textrm{obs}}$. A third measure, known as the $5\sigma$ discovery potential, is the signal intensity at which 50\% of the simulated signal pseudo-experiments exceed the $5\sigma$ quantile (defined as the quantile of one-sided $5\sigma$ coverage of a standard normal, $1-2.86652\times10^{-7}$) of the $\textrm{TS}_{\textrm{bkg}}$ distribution. Upper limits and discovery potentials for all sources in the variability-selected catalog can be found in \ref{fig:ulplot} for two different choices of spectral index.

\section{Additional Source Information and Results}
\label{AppB}

Here, we provide several figures and tables to further illustrate the searches performed in this work. Additionally, we provide summary plots of the best-fit results of each search. 

\begin{figure*}[h!]
    \subfloat{%
        \includegraphics[width=.5\linewidth]{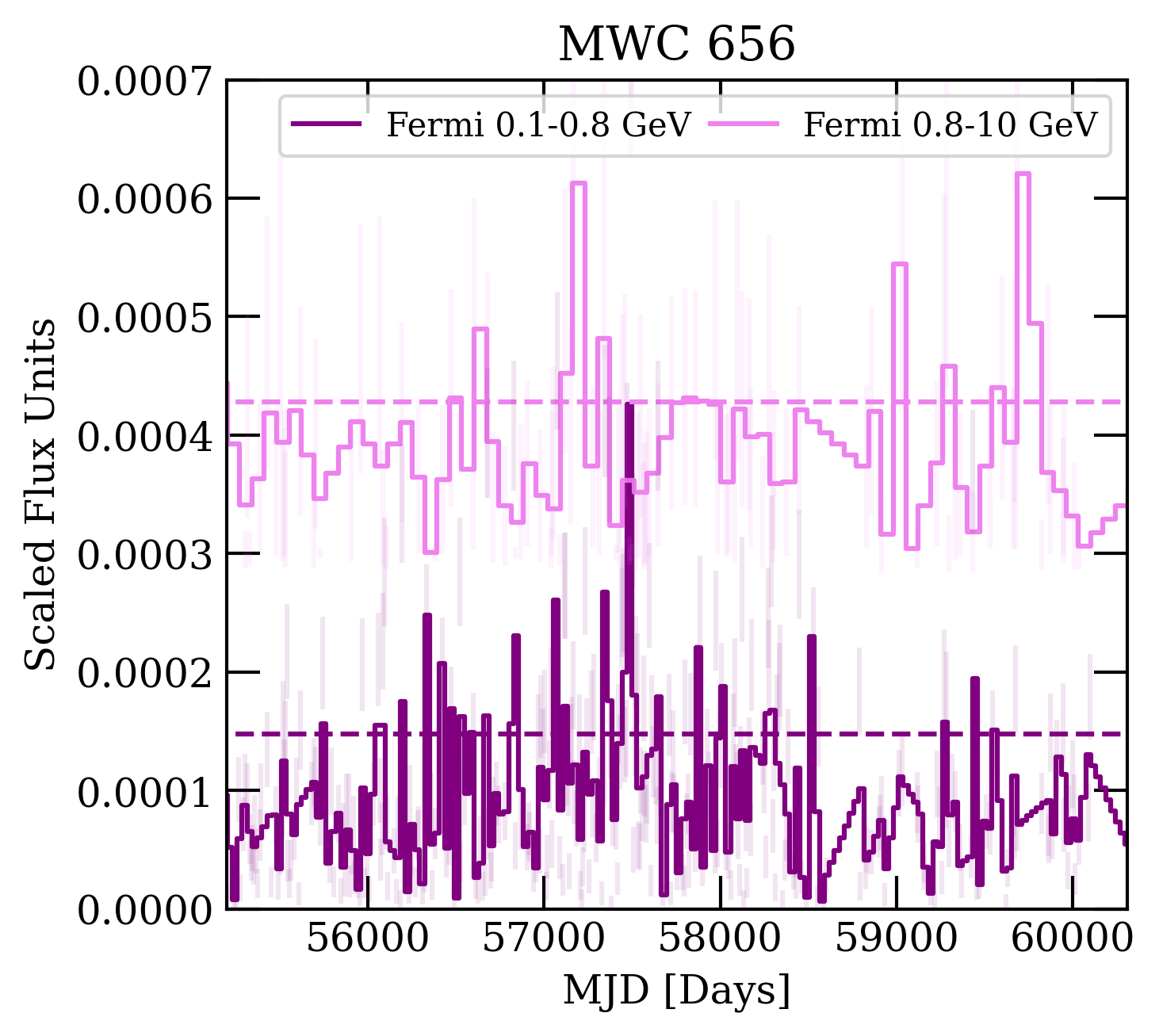}%
    }\hfill
    \subfloat{%
        \includegraphics[width=.5\linewidth]{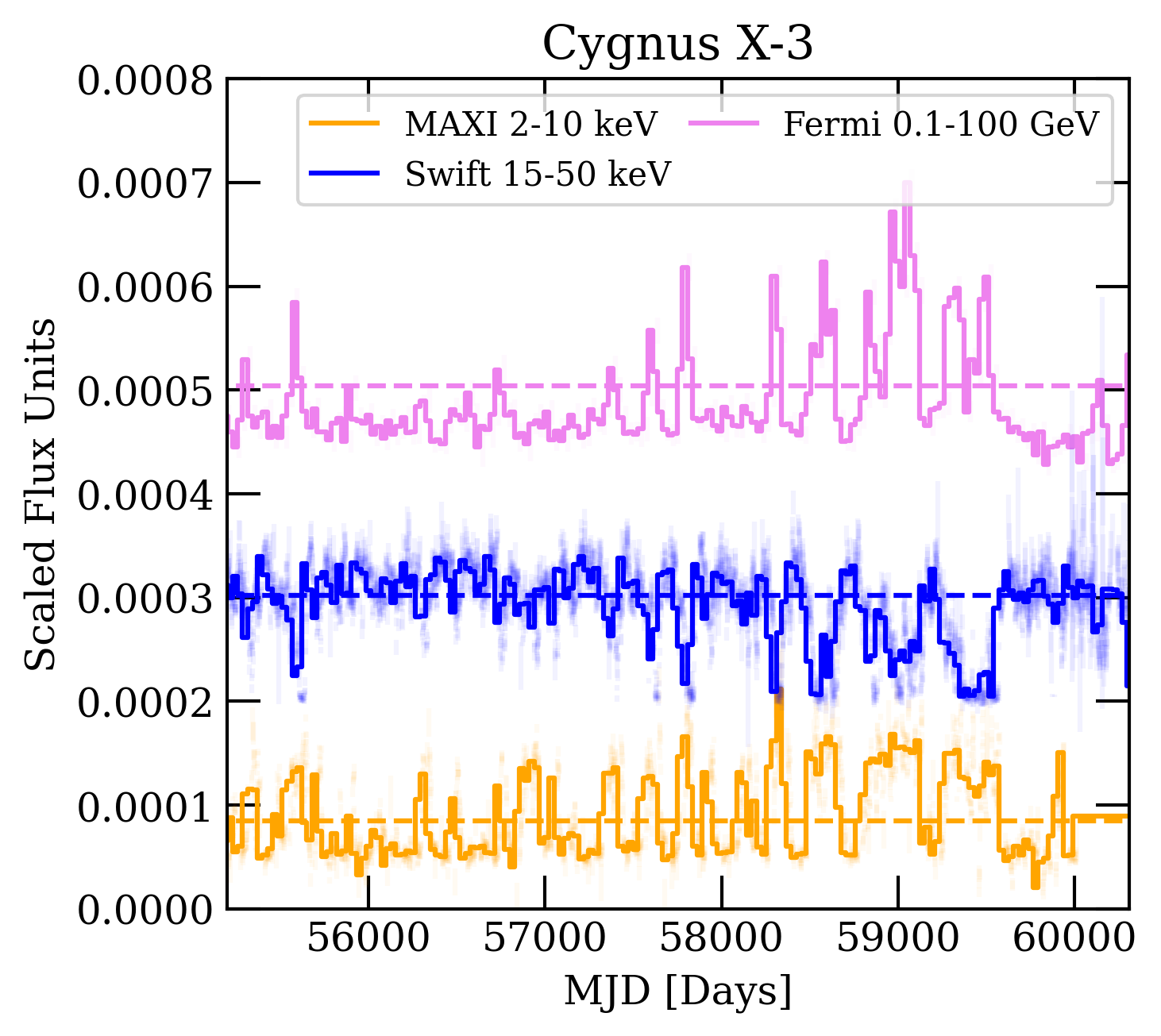}%
    }\\
    \subfloat{%
        \includegraphics[width=.5\linewidth]{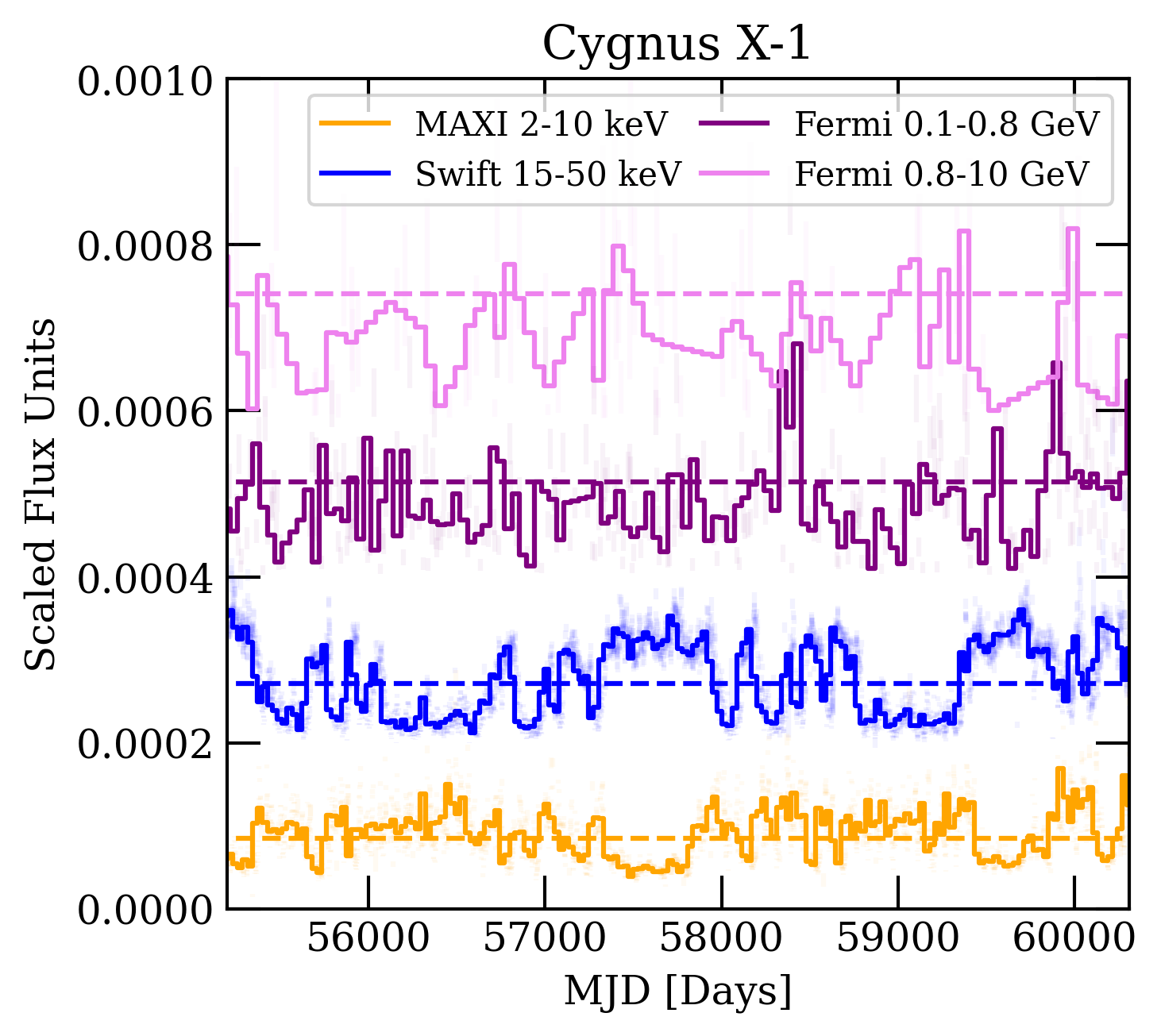}%
    }\hfill
    \subfloat{%
        \includegraphics[width=.5\linewidth]{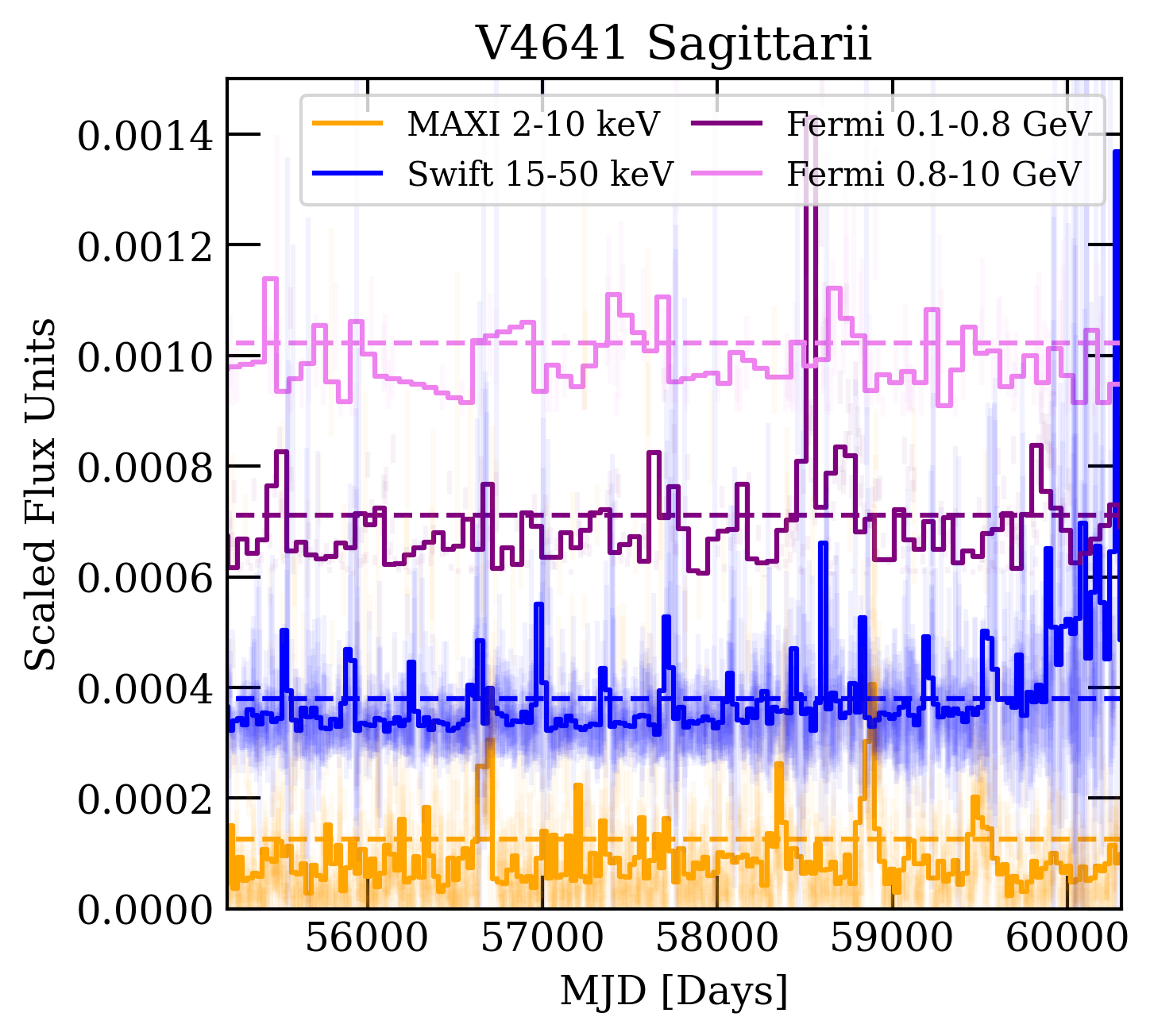}%
    }
    \caption{Scaled temporal PDFs for additional sources considered in the model-motivated search. In this plot, we provide normalized temporal PDFs constructed from MAXI, Swift and Fermi-LAT public light curves for MWC 656, Cygnus X-3. Cygnus X-1 and V4641 Sagitarii. We acknowledge that MWC 656 may be a relatively dim, soft gamma-ray source. It is likely that signal contamination from the 72-day precession of the International Space Station (ISS) may be present in the MAXI data, so the corresponding light curve is not considered in this analysis \citep{Mihara_2022}. The original instrument data is scaled by the normalization constant and plotted with flux uncertainties in the same color with a higher transparency as each PDF. We plot a line indicating the relative threshold value assumed in construction of each baseline-shifted temporal PDF. To allow for comparison, each subsequent PDF, data set and threshold is offset in a given plot by a constant amount.}
    \label{fig:all_src_temp_mods}
\end{figure*}

\begin{table*}[h]
\begin{center}
\caption{Parameters Relevant to All Analyses of the Model-Motivated Search.}
\begin{tabular}{c c c c c }
\hline \hline
Source Name & Instrument & Energy Band & Period Range [days] & Selected Threshold [photon flux] \\ \hline
\multirow{2}{*}{\parbox{3cm}{\centering MWC 656}}  & Fermi (Low) & $100-800$ MeV & $-50$, $+50$ & 20.0 \\ \cline{2-5}
 & Fermi (High)  & $0.8-10$ GeV & $-50$, $+50$ & 2.0 \\ \hline 
 \multirow{3}{*}{\parbox{3cm}{\centering Cygnus X-3}} & MAXI & $2-20$ keV & $-150$, $+150$ & 0.65 \\ \cline{2-5}
 & Swift & $15-50$ keV & $-150$, $+150$ & 0.0375 \\ \cline{2-5}
 & Fermi  & $0.1-100$ GeV & $-50$, $+50$ & $4.0\times10^{-7}$ \\ \hline 
\multirow{4}{*}{\parbox{3cm}{\centering  Cygnus X-1}} & MAXI & $2-20$ keV & $-150$, $+150$ & 2.0 \\ \cline{2-5}
 & Swift & $15-50$ keV & $-150$, $+150$ & 0.1 \\ \cline{2-5}
 & Fermi (Low) & $100-800$ MeV & $-50$, $+50$ & 30.0 \\ \cline{2-5}
 & Fermi (High) & $0.8-10$ GeV & $-50$, $+50$ & 4.0 \\ \hline 
 \multirow{4}{*}{\parbox{3cm}{\centering  MAXI J1836-194}} & MAXI & $2-20$ keV & $-150$, $+150$ & 0.03 \\ \cline{2-5}
 & Swift & $15-50$ keV & $-150$, $+150$ & $2.5\times10^{-3}$ \\ \cline{2-5}
 & Fermi (Low) & $100-800$ MeV & $-50$, $+50$ & 50.0 \\ \cline{2-5}
 & Fermi (High) & $0.8-10$ GeV & $-50$, $+50$ & 3.0 \\ \hline 
 \multirow{4}{*}{\parbox{3cm}{\centering V4641 Sagittarii }} & MAXI & $2-20$ keV & $-200$, $+200$ & 0.05\\ \cline{2-5}
 & Swift & $15-50$ keV & $-200$, $+200$ & $2.5\times10^{-3}$ \\ \cline{2-5}
 & Fermi (Low) & $100-800$ MeV & $-50$, $+50$ & 40.0 \\ \cline{2-5}
 & Fermi (High) & $0.8-10$ GeV & $-50$, $+50$ & 3.0 \\
\hline \hline
\end{tabular}
\tablecomments{Here, we provide the source, instrument used for multi-wavelength data and energy band, as well as the chosen lag range and selected flux threshold relevant to the model-motivated source analyses. In the case of X-ray data, the selected lag range was roughly based on the scale of variability seen in X-ray data, assumed to be associated with a varying accretion state. In the case of each gamma-ray light curve, we assume a smaller lag between gamma-ray variability and neutrino variability, potentially associated with the opacity of the jet. We provide the selected threshold in units of photon flux, photons/cm$^{2}$/s.}
\label{tab:search_params}
\end{center}
\end{table*}

\begin{table*}[h]
\begin{center}
\caption{Best-Fit Results and Upper Limits for the Periodic Analyses of the Model-Motivated Search.}
\begin{tabular}{ cccccccc }
\hline \hline
 Source Name & TS & $\hat{n}_s$ & $\hat{\gamma}$ & $\hat{T}_{\textrm{lag}}$ & $p$-value & U.L.$^{90\%}_{E^{-2}}$ & U.L.$^{90\%}_{E^{-3}}$ \\ \hline 
 MWC 656 & 0.0 & 0.0 & 3.25 & $-15.09$ & 1.0 & 0.01 & 0.23 \\
 Cygnus X-3 & 1.45 & 15.47 & 2.5 & $-0.05$ & 0.34 & 0.02 & 0.36 \\
 Cygnus X-1 & 0.37 & 7.66 & 4.0 & $-0.78$ & 0.59 & 0.01 & 0.25 \\
 MAXI J1836-194  & 9.09 & 92.23 & 2.78 & $-0.14$ & 0.2 & 0.07 & 6.65 \\
 V4641 Sagittarii  & 8.24 & 50.56 & 2.56 & $-0.7$ & 0.3 & 0.07 & 6.14 \\
\hline  \hline
\end{tabular}
\tablecomments{Here, we list the best-fit $\hat{n}_s$, $\hat{\gamma}$ and $\hat{T}_{\textrm{lag}}$ for each fit, as well as the TS and local $p$-value. Upper limits are presented for two neutrino energy flux assumptions of $\gamma=2$ and $\gamma=3$ in units of TeV/cm$^{2}$ at 1 TeV. The listed upper limits are scaled up by a factor of 100 for presentation.  }
\label{tab:periodic_results}
\end{center}
\end{table*}

\begin{table*}[h]
\begin{center}
\caption{Best-Fit Results and Upper Limits for the Multi-Wavelength Analyses of the Model-Motivated Search.}
\begin{tabular}{ cccccccccc }
\hline \hline
Temporal Model & Source Name & Instrument & TS & $\hat{n}_s$ & $\hat{\gamma}$ & $\hat{T}_{\textrm{lag}}$ & $p$-value & U.L.$^{90\%}_{E^{-2}}$ & U.L.$^{90\%}_{E^{-3}}$ \\
\hline 
\multirow{18}{*}{Linear Interpolation} 
  & \multirow{2}{*}{MWC 656} & Fermi (Low) & 0.0 & 0.0 & 3.5 & $-50.0$ & 1.0 & 0.03 & 0.48 \\ \cline{3-3}
  &                                        & Fermi (High) & 0.0 & 0.0 & 3.0 & 30.0 & 1.0 & 0.03 & 0.45 \\ \cline{2-3}
  & \multirow{3}{*}{Cygnus X-3} & MAXI & 1.06 & 11.58 & 2.46 & $-149.96$ & 0.5 & 0.03 & 0.65 \\ \cline{3-3}
  &                                        & Swift & 1.37 & 19.64 & 4.0 & 50.02 & 0.41 & 0.04 & 0.71 \\ \cline{3-3}
  &                                        & Fermi & 0.83 & 4.59 & 2.02 & 30.0 & 0.47 & 0.03 & 0.63 \\ \cline{2-3}
    & \multirow{4}{*}{Cygnus X-1} & MAXI & 0.7 & 11.77 & 4.0 & 99.99 & 0.49 & 0.03 & 0.61 \\ \cline{3-3}
  &                                        & Swift & 0.32 & 6.42 & 4.0 & 132.45 & 0.67 & 0.03 & 0.67 \\ \cline{3-3}
  &                                        & Fermi (Low) & 0.23 & 5.92 & 3.32 & $-20.01$ & 0.69 & 0.03 & 0.63 \\ \cline{3-3}
  &                                        & Fermi (High) & 0.03 & 2.16 & 4.0 & $-49.98$ & 0.74 & 0.03 & 0.54 \\ \cline{2-3}
    & \multirow{4}{*}{MAXI J1836-194} & MAXI & 10.36 & 40.51 & 2.3 & $-80.01$ & 0.23 & 0.16 & 13.97 \\ \cline{3-3}
  &                                        & Swift & 12.91 & 29.98 & 2.19 & $-29.04$ & 0.1 & 0.18 & 8.64 \\ \cline{3-3}
  &                                        & Fermi (Low) & 8.72 & 43.56 & 2.94 & 30.0 & 0.11 & 0.08 & 6.27 \\ \cline{3-3}
  &                                        & Fermi (High) & 6.79 & 98.17 & 3.06 & $-50.0$ & 0.29 & 0.14 & 13.31 \\ \cline{2-3}
 & \multirow{4}{*}{V4641 Sagittarii} & MAXI & 11.7 & 83.51 & 2.75 & $-140.54$ & 0.24 & 0.17 & 14.50 \\ \cline{3-3}
 &                                        & Swift & 12.04 & 46.55 & 2.53 & $-120.0$ & 0.19 & 0.20 & 14.78 \\ \cline{3-3}
 &                                        & Fermi (Low)  & 8.1 & 55.97 & 2.77 & 20.49 & 0.27 & 0.14 & 11.10 \\ \cline{3-3}
  &                                        & Fermi (High) & 11.78 & 66.25 & 2.65 & $-40.01$ & 0.11 & 0.20 & 15.74 \\ \hline 

 \multirow{18}{*}{Baseline-Shifted} 
  & \multirow{2}{*}{MWC 656} & Fermi (Low) & 0.05 & 1.3 & 4.0 & $-20.42$ & 0.95 & 0.01 & 0.11 \\ \cline{3-3}
  &                                        & Fermi (High) & 0.0 & 0.1 & 4.0 & 20.0 & 0.89 & 0.01 & 0.09 \\ \cline{2-3}
  & \multirow{3}{*}{Cygnus X-3} & MAXI & 1.66 & 9.01 & 2.38 & $-149.96$ & 0.63 & 0.01 & 0.25 \\ \cline{3-3}
  &                                        & Swift & 4.07 & 23.08 & 4.0 & 20.0 & 0.34 & 0.02 & 0.41 \\ \cline{3-3}
  &                                        & Fermi & 1.61 & 2.14 & 1.64 & 30.0 & 0.48 & 0.01 & 0.16 \\ \cline{2-3}
    & \multirow{4}{*}{Cygnus X-1} & MAXI & 4.48 & 24.13 & 4.0 & 99.98 & 0.24 & 0.02 & 0.41 \\ \cline{3-3}
  &                                        & Swift & 0.26 & 3.93 & 4.0 & 130.72 & 0.83 & 0.02 & 0.44 \\ \cline{3-3}
  &                                        & Fermi (Low) & 2.23 & 6.39 & 2.52 & $-20.0$ & 0.41 & 0.01 & 0.21 \\ \cline{3-3}
  &                                        & Fermi (High) & 0.22 & 2.55 & 4.0 & 0.0 & 0.82 & 0.01 & 0.18 \\ \cline{2-3}
    & \multirow{4}{*}{MAXI J1836-194} & MAXI & 13.33 & 9.81 & 2.03 & $-80.0$ & 0.04 & 0.04 & 2.28 \\ \cline{3-3}
  &                                        & Swift & 12.2 & 12.68 & 1.96 & $-27.77$ & 0.08 & 0.10 & 3.11 \\ \cline{3-3}
  &                                        & Fermi (Low) & 8.12 & 30.58 & 2.96 & 10.0 & 0.1 & 0.03 & 2.22 \\ \cline{3-3}
  &                                        & Fermi (High) & 5.35 & 28.54 & 3.06 & 30.0 & 0.25 & 0.03 & 2.35 \\ \cline{2-3}
 & \multirow{4}{*}{V4641 Sagittarii} & MAXI & 8.68 & 40.03 & 3.19 & $-159.7$ & 0.38 & 0.03 & 2.23 \\ \cline{3-3}
 &                                        & Swift & 11.45 & 25.53 & 2.46 & $-120.0$ & 0.16 & 0.12 & 6.61 \\  \cline{3-3}
 &                                        & Fermi (Low) & 4.54 & 17.13 & 2.89 & 20.4 & 0.39 & 0.03 & 1.55 \\ \cline{3-3}
  &                                        & Fermi (High) & 10.4 & 29.1 & 2.47 & $-40.0$ & 0.08 & 0.06 & 4.0 \\ \hline 
  \hline
\end{tabular}
\tablecomments{Here, we provide the best-fit $\hat{n}_s$, $\hat{\gamma}$ and $\hat{T}_{\textrm{lag}}$ for each analysis. The resulting TS and local $p$-value is provided in each case. Upper limits are determined for two neutrino energy flux assumptions of $\gamma=2$ and $\gamma=3$ in units of TeV/cm$^{2}$ at 1 TeV. The listed upper limits are scaled up by a factor of 100 for presentation.}
\label{tab:selected_results}
\end{center}
\end{table*}

\begin{figure}[tb]
\centering
\includegraphics[width=1.0\linewidth]{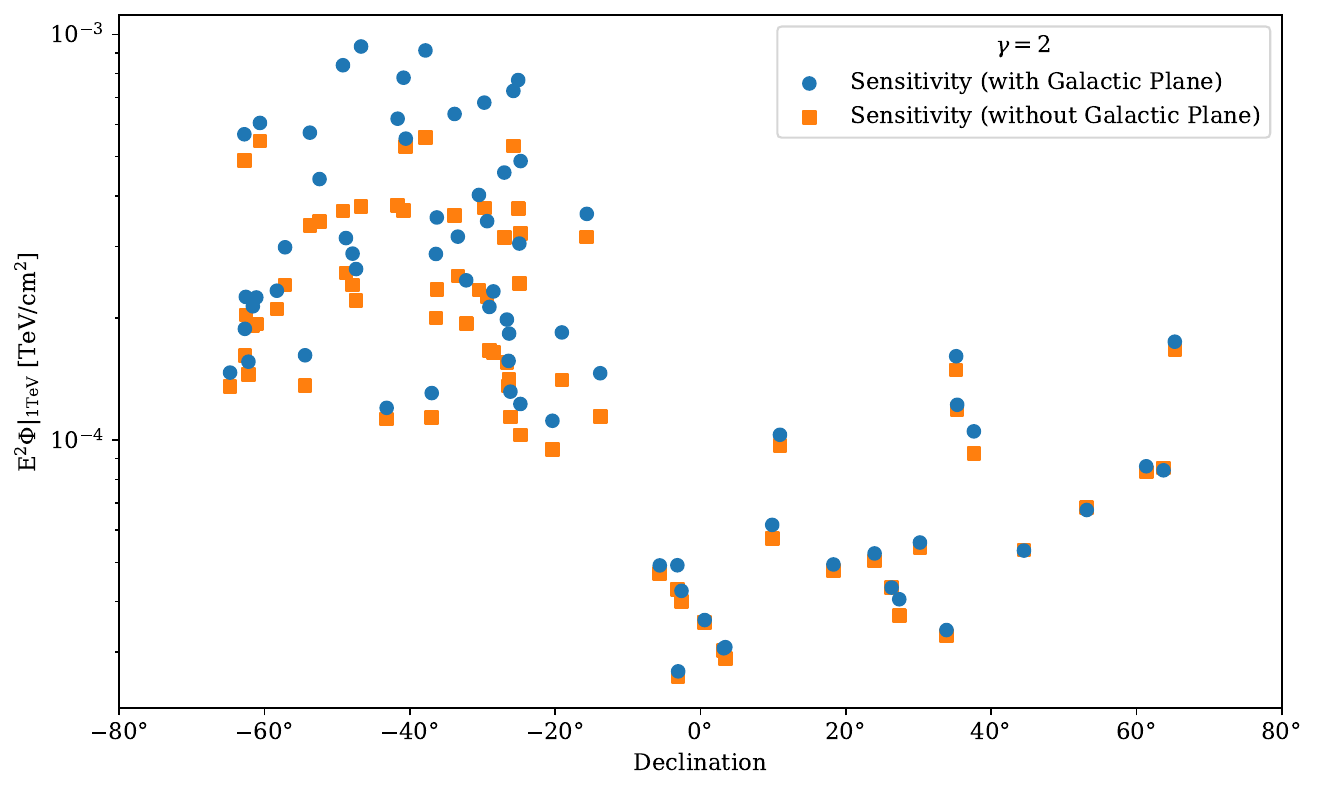}
\caption{The sensitivity to a spectral index of $\gamma=2.0$ for the 75 sources in the variability-selected search, shown with (blue circles) and without (orange squares) accounting for the Galactic plane. For most sources, sensitivity degrades by 10-20\%.}
\label{fig:gp_nogp_sens}
\end{figure}

\begin{figure*}[h!]
    \subfloat{%
        \includegraphics[width=0.9\linewidth]{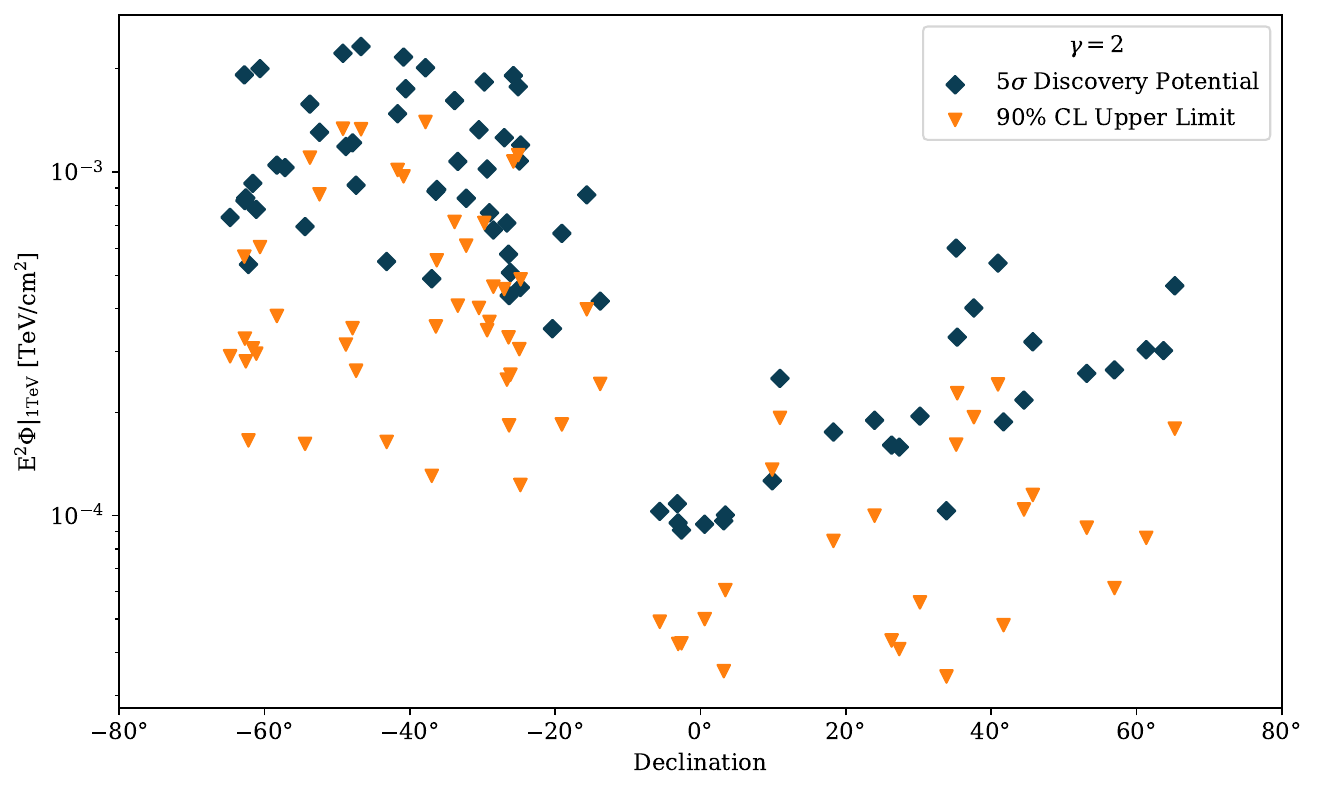}%
    }\hfill
    \subfloat{%
        \includegraphics[width=0.9\linewidth]{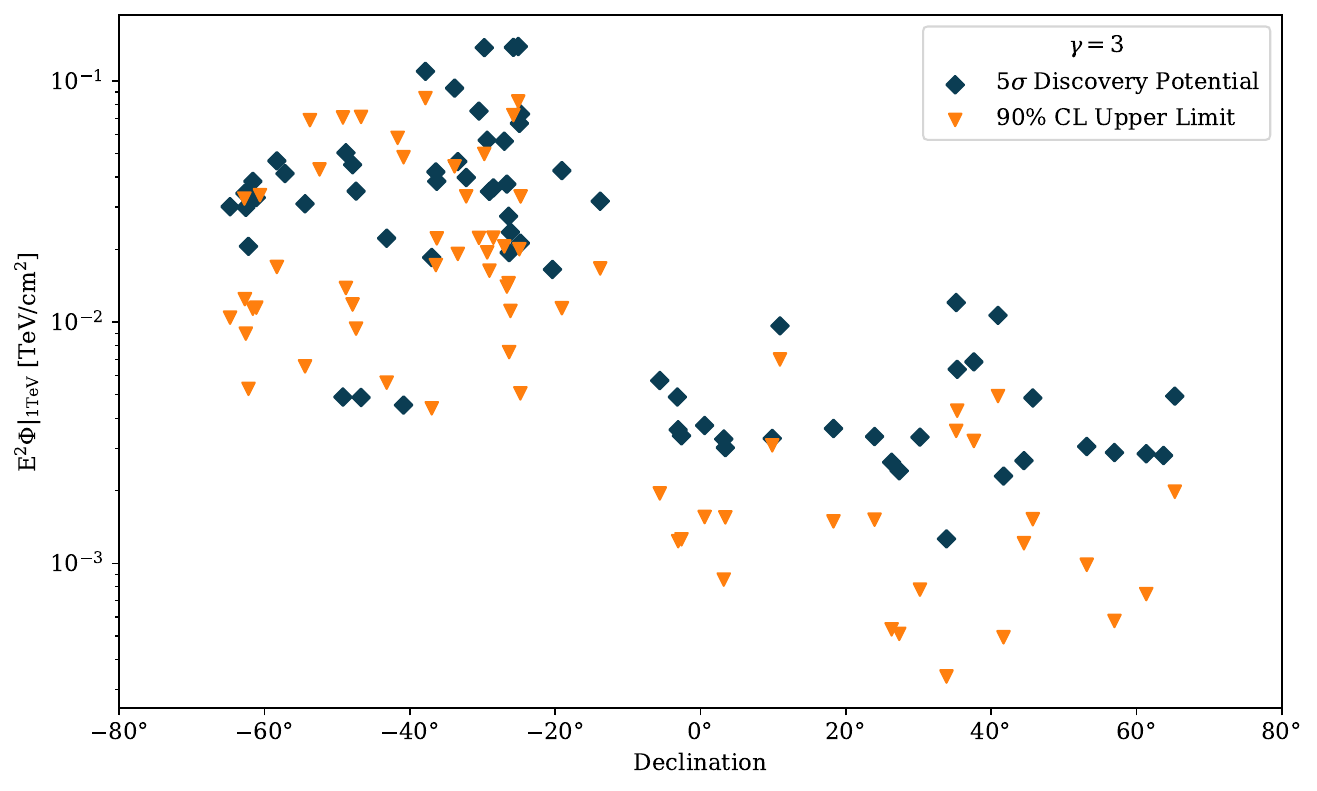}%
    }\\
    \caption{Results for the 75 sources in the variability-selected search for spectral indices $\gamma=2$ (top) and $\gamma=3$ (bottom), showing the 5$\sigma$ discovery potential (large dark blue diamonds) and 90\% CL upper limits (orange triangles).}
    \label{fig:individual_uls}
\end{figure*}

\clearpage

\startlongtable
\begin{deluxetable*}{lcccccccccc}
\tablecaption{Individual Source Parameters, Best-Fit Results and Flux Upper Limits for the Variability-Selected Search.}
\label{tab:sourceresults}
\startdata
Source Name & Dec [$^\circ$] & RA [$^\circ$] & TS & $\hat{n}_s$ & $\hat{\gamma}$ & $\hat{f}_{\textrm{threshold}}$ & $\hat{T}_{\textrm{lag}}$ & $p$-value & UL$^{90\%}_{E^{-2}}$ & UL$^{90\%}_{E^{-3}}$ \\
\hline
IGR J00370+6122 & 61.36 & 9.29 & 1.01 & 4.76 & 2.39 & 4.94 & 7.00 & 0.780 & 0.00009 & 0.00075 \\
3A 0114+650 & 65.29 & 19.51 & 6.52 & 29.27 & 4.00 & 5.91 & $-4.79$ & 0.484 & 0.00018 & 0.00198 \\
4U 0115+634 & 63.74 & 19.63 & 0.69 & 3.48 & 4.00 & 3.95 & $-3.32$ & 0.943 & 0.00008 & 0.00066 \\
V0332+53 & 53.17 & 53.75 & 2.08 & 3.32 & 3.14 & 84.90 & $-1.84$ & 0.308 & 0.00009 & 0.00099 \\
LSV+44 17 & 44.53 & 70.25 & 6.19 & 10.49 & 2.49 & 94.19 & 0.37 & 0.085 & 0.00010 & 0.00121 \\
1A 0535+262 & 26.32 & 84.72 & 0.00 & 0.00 & 1.00 & 81.93 & $-7.00$ & 0.799 & 0.00004 & 0.00053 \\
GS 0834-430 & $-43.19$ & 128.98 & 4.06 & 9.84 & 4.00 & 0.01 & $-1.11$ & 0.346 & 0.00016 & 0.00561 \\
Vela X-1 & $-40.55$ & 135.53 & 5.16 & 33.91 & 3.27 & 48.65 & 5.52 & 0.929 & 0.00055 & 0.03664 \\
GRO J1008-57 & $-58.30$ & 152.43 & 7.33 & 12.85 & 3.93 & 79.49 & $-1.93$ & 0.214 & 0.00038 & 0.01693 \\
Cen X-3 & $-60.62$ & 170.31 & 6.20 & 66.73 & 2.71 & 73.54 & 1.84 & 0.882 & 0.00061 & 0.03360 \\
IGR J11435-6109 & $-61.13$ & 176.00 & 8.70 & 18.77 & 1.00 & 12.15 & 2.58 & 0.323 & 0.00030 & 0.01149 \\
H 1145-619 & $-62.21$ & 177.00 & 6.81 & 7.06 & 1.00 & 60.58 & $-6.25$ & 0.453 & 0.00017 & 0.00529 \\
GX 301-2 & $-62.77$ & 186.66 & 7.47 & 2.94 & 1.00 & 38.39 & 7.00 & 0.876 & 0.00057 & 0.03254 \\
GX 304-1 & $-61.60$ & 195.32 & 11.34 & 46.71 & 2.66 & 77.47 & 7.00 & 0.293 & 0.00031 & 0.01137 \\
Ginga 1354-645 & $-64.73$ & 209.54 & 7.91 & 9.11 & 2.32 & 58.42 & 7.00 & 0.120 & 0.00029 & 0.01044 \\
H 1417-624 & $-62.70$ & 215.30 & 8.33 & 10.78 & 1.41 & 3.08 & $-5.02$ & 0.142 & 0.00033 & 0.01245 \\
Cir X-1 & $-57.17$ & 230.17 & 5.68 & 14.48 & 1.00 & 99.06 & $-3.31$ & 0.900 & 0.00030 & 0.01119 \\
4U 1543-62 & $-62.57$ & 236.98 & 10.71 & 28.04 & 1.00 & 98.38 & $-6.29$ & 0.364 & 0.00028 & 0.00896 \\
H 1553-542 & $-54.41$ & 239.46 & 0.61 & 4.40 & 3.53 & 67.37 & 2.57 & 0.875 & 0.00016 & 0.00656 \\
H 1608-522 & $-52.42$ & 243.18 & 19.36 & 82.81 & 3.46 & 2.06 & 0.37 & 0.049 & 0.00086 & 0.04295 \\
Sco X-1 & $-15.64$ & 244.98 & 9.06 & 6.68 & 2.24 & 82.29 & $-2.53$ & 0.433 & 0.00040 & 0.05792 \\
4U 1624-490 & $-49.20$ & 247.01 & 16.83 & 98.89 & 2.81 & 0.00 & $-7.00$ & 0.068 & 0.00134 & 0.07051 \\
AX J1631.9-4752 & $-47.87$ & 248.01 & 12.71 & 45.09 & 2.44 & 0.00 & $-6.26$ & 0.380 & 0.00035 & 0.01184 \\
4U 1630-472 & $-47.39$ & 248.50 & 6.47 & 34.65 & 4.00 & 0.00 & 6.25 & 0.662 & 0.00026 & 0.00941 \\
IGR J16393-4643 & $-46.71$ & 249.78 & 15.73 & 88.58 & 2.72 & 1.21 & $-2.47$ & 0.089 & 0.00133 & 0.07091 \\
4U 1636-536 & $-53.75$ & 250.23 & 18.65 & 85.44 & 2.80 & 22.48 & 0.37 & 0.026 & 0.00110 & 0.06873 \\
Her X-1 & 35.34 & 254.46 & 10.91 & 12.19 & 1.00 & 74.95 & $-6.24$ & 0.104 & 0.00023 & 0.00429 \\
EXO 1657-419 & $-41.67$ & 255.20 & 20.03 & 88.05 & 3.07 & 5.53 & $-1.11$ & 0.071 & 0.00101 & 0.05808 \\
XTE J1701-407 & $-40.86$ & 255.44 & 9.15 & 68.82 & 3.47 & 9.81 & $-6.43$ & 0.354 & 0.00097 & 0.04825 \\
GX 339-4 & $-48.79$ & 255.71 & 1.46 & 6.68 & 2.00 & 0.00 & $-6.26$ & 0.827 & 0.00031 & 0.01385 \\
4U 1700-377 & $-37.84$ & 255.99 & 22.85 & 76.22 & 2.46 & 2.02 & $-1.84$ & 0.071 & 0.00140 & 0.08482 \\
4U 1700+24 & 23.97 & 256.64 & 7.40 & 3.76 & 2.30 & 70.43 & $-3.32$ & 0.097 & 0.00010 & 0.00152 \\
IGR J17091-3624 & $-36.41$ & 257.28 & 7.09 & 4.40 & 1.75 & 71.41 & 6.26 & 0.333 & 0.00036 & 0.01724 \\
IGR J17252-3616 & $-36.28$ & 261.30 & 18.82 & 84.98 & 2.60 & 7.17 & $-7.00$ & 0.138 & 0.00055 & 0.02225 \\
GX 354-0 & $-33.83$ & 262.99 & 10.03 & 52.22 & 2.54 & 0.00 & $-7.00$ & 0.375 & 0.00072 & 0.04424 \\
GX 1+4 & $-24.75$ & 263.01 & 7.02 & 60.30 & 2.69 & 0.00 & $-6.26$ & 0.557 & 0.00049 & 0.03318 \\
Rapid Burster & $-33.39$ & 263.35 & 12.39 & 48.50 & 2.74 & 0.00 & $-6.26$ & 0.339 & 0.00041 & 0.01918 \\
XB 1732-304 & $-30.48$ & 263.95 & 2.82 & 11.22 & 2.31 & 24.07 & 6.13 & 0.625 & 0.00040 & 0.02235 \\
SLX 1735-269 & $-26.99$ & 264.57 & 9.10 & 25.80 & 4.00 & 37.21 & $-5.53$ & 0.625 & 0.00046 & 0.02060 \\
XTE J1739-285 & $-28.50$ & 264.98 & 15.07 & 44.66 & 2.38 & 0.00 & $-1.10$ & 0.044 & 0.00046 & 0.02238 \\
1E 1740.7-2942 & $-29.75$ & 265.98 & 7.06 & 30.02 & 2.17 & 0.00 & $-4.05$ & 0.468 & 0.00071 & 0.04978 \\
AX J1744.8-2921 & $-29.36$ & 266.21 & 3.89 & 38.41 & 2.77 & 0.00 & $-5.43$ & 0.796 & 0.00035 & 0.01945 \\
Swift J1745.1-2624 & $-26.40$ & 266.30 & 11.54 & 36.81 & 3.11 & 0.00 & 0.44 & 0.053 & 0.00033 & 0.01449 \\
IGR J17464-3213 & $-32.23$ & 266.56 & 16.34 & 44.97 & 2.93 & 24.04 & 1.84 & 0.015 & 0.00061 & 0.03322 \\
EXO 1745-248 & $-24.78$ & 267.02 & 1.51 & 3.19 & 4.00 & 82.42 & $-4.05$ & 0.872 & 0.00012 & 0.00507 \\
H 1745-203 & $-20.37$ & 267.23 & 0.76 & 2.34 & 3.87 & 74.75 & $-6.27$ & 0.970 & 0.00011 & 0.00442 \\
AX J1749.1-2639 & $-26.64$ & 267.29 & 4.55 & 6.32 & 1.70 & 0.00 & $-6.34$ & 0.328 & 0.00025 & 0.01405 \\
SAX J1750.8-2900 & $-29.04$ & 267.60 & 8.48 & 16.00 & 3.16 & 39.35 & $-2.59$ & 0.119 & 0.00037 & 0.01635 \\
IGR J17544-2619 & $-26.33$ & 268.61 & 9.44 & 37.86 & 2.50 & 0.00 & 4.79 & 0.557 & 0.00018 & 0.00752 \\
GX 5-1 & $-25.08$ & 270.28 & 18.24 & 71.89 & 2.47 & 16.47 & 7.00 & 0.114 & 0.00112 & 0.08212 \\
GRS 1758-258 & $-25.74$ & 270.30 & 15.13 & 32.43 & 2.34 & 55.80 & $-0.37$ & 0.196 & 0.00107 & 0.07211 \\
SAX J1808.4-3658 & $-36.98$ & 272.12 & 4.55 & 3.89 & 4.00 & 98.02 & 1.11 & 0.594 & 0.00013 & 0.00440 \\
XTE J1810-189 & $-19.07$ & 272.59 & 2.02 & 8.93 & 2.36 & 0.00 & 2.58 & 0.589 & 0.00018 & 0.01143 \\
SAX J1810.8-2609 & $-26.15$ & 272.69 & 9.57 & 26.07 & 1.00 & 64.19 & 6.23 & 0.097 & 0.00026 & 0.01113 \\
SWIFT J1821.8-1348 & $-13.79$ & 275.48 & 15.40 & 30.11 & 3.22 & 76.61 & $-1.84$ & 0.132 & 0.00024 & 0.01669 \\
IGR J18410-0535 & $-5.60$ & 280.25 & 2.80 & 4.51 & 4.00 & 1.59 & 1.84 & 0.869 & 0.00005 & 0.00195 \\
IGR J18483-0311 & $-3.17$ & 282.07 & 2.64 & 0.55 & 4.00 & 96.37 & 6.82 & 0.907 & 0.00005 & 0.00187 \\
EXO 1846-031 & $-3.06$ & 282.32 & 4.58 & 11.78 & 1.00 & 56.97 & $-3.37$ & 0.185 & 0.00004 & 0.00124 \\
XTE J1855-026 & $-2.60$ & 283.88 & 4.52 & 2.41 & 2.16 & 58.89 & 0.37 & 0.672 & 0.00004 & 0.00126 \\
XTE J1858+034 & 3.43 & 284.69 & 7.42 & 9.51 & 2.88 & 57.20 & 5.53 & 0.063 & 0.00006 & 0.00155 \\
HT1900.1-2455 & $-24.92$ & 285.04 & 0.74 & 7.02 & 2.85 & 79.51 & $-2.70$ & 0.802 & 0.00031 & 0.02006 \\
4U 1901+03 & 3.21 & 285.91 & 1.48 & 2.24 & 4.00 & 80.88 & 1.11 & 0.419 & 0.00004 & 0.00086 \\
Aql X-1 & 0.58 & 287.82 & 6.88 & 5.30 & 1.00 & 88.89 & 4.18 & 0.294 & 0.00005 & 0.00156 \\
IGR J19140+0951 & 9.88 & 288.52 & 17.60 & 43.19 & 2.92 & 8.27 & $-7.00$ & 0.009 & 0.00014 & 0.00309 \\
GRS 1915+105 & 10.95 & 288.80 & 12.28 & 8.18 & 3.73 & 50.80 & 4.79 & 0.063 & 0.00019 & 0.00700 \\
IGR J19294+1816 & 18.31 & 292.48 & 6.55 & 15.08 & 1.24 & 1.61 & $-7.00$ & 0.132 & 0.00008 & 0.00149 \\
XTE J1946+274 & 27.36 & 296.41 & 1.36 & 9.09 & 1.30 & 9.11 & 5.59 & 0.492 & 0.00004 & 0.00051 \\
KS 1947+300 & 30.21 & 297.39 & 0.00 & 0.00 & 3.25 & 0.08 & $-1.11$ & 0.799 & 0.00006 & 0.00078 \\
Cyg X-1 & 35.20 & 299.59 & 1.94 & 2.37 & 3.25 & 42.37 & $-4.79$ & 0.575 & 0.00016 & 0.00354 \\
V404 Cyg & 33.87 & 306.02 & 2.97 & 1.38 & 4.00 & 65.55 & $-5.59$ & 0.593 & 0.00003 & 0.00034 \\
EXO 2030+375 & 37.64 & 308.06 & 5.90 & 8.34 & 1.00 & 1.52 & 3.31 & 0.095 & 0.00019 & 0.00322 \\
Cyg X-3 & 40.96 & 308.11 & 5.83 & 17.39 & 4.00 & 64.04 & 7.00 & 0.323 & 0.00024 & 0.00494 \\
GRO J2058+42 & 41.72 & 314.75 & 2.11 & 20.28 & 1.00 & 70.29 & $-1.84$ & 0.594 & 0.00005 & 0.00049 \\
SAX J2103.5+4545 & 45.75 & 315.90 & 4.35 & 7.37 & 1.37 & 57.22 & 1.34 & 0.347 & 0.00011 & 0.00153 \\
Ginga 2138+56 & 56.99 & 324.88 & 1.13 & 1.79 & 4.00 & 70.01 & $-7.00$ & 0.687 & 0.00006 & 0.00058 \\
\hline
\enddata
\tablecomments{Here, we provide the source position, best-fit $\hat{n}_s$, $\hat{\gamma}$, $\hat{f}_{\textrm{threshold}}$ (as a percentage of the maximum x-ray flux value) and $\hat{T}_{\textrm{lag}}$ for each fit and the resulting $\textrm{TS}$ and local $p$-value. Upper limits are determined for two neutrino energy flux assumptions of $\gamma=2$ and $\gamma=3$ in units of TeV/cm$^2$ at 1 TeV.}
\end{deluxetable*}

\bibliographystyle{aasjournal}
\bibliography{main}

\end{document}